\documentclass[aps,prd,10pt,twocolumn,english,superscriptaddress,nofootinbib,longbibliography]{revtex4-2}
\usepackage[T1]{fontenc}
\usepackage{lmodern}
\usepackage[english]{babel}
\usepackage{amsmath,amssymb,bm}
\usepackage{graphicx}
\usepackage{hyperref}
\usepackage{orcidlink}

\newcommand{\dd}{\mathrm{d}}
\newcommand{\ee}{\mathrm{e}}
\newcommand{\cE}{\mathcal E}
\newcommand{\cJ}{\mathcal J}
\newcommand{\cR}{\mathcal R}
\newcommand{\cU}{\mathcal U}

\begin{document}

\title{Charged and spinning test particles, twin-peak QPOs, and photon rings around a Kalb--Ramond--ModMax black hole with perfect-fluid dark matter}

\author{F. M. Belchior\,\orcidlink{0009-0006-8675-7849}}
\email{belchioro@fisica.ufc.br}
\affiliation{Departamento de F\'isica, Universidade Federal da Para\'iba,\\
Centro de Ci\^encias Exatas e da Natureza, 58051-970 Jo\~ao Pessoa, Para\'iba, Brazil}

\author{F. C. E. Lima\,\orcidlink{0000-0002-9773-710X}}
\email{cleiton.estevao@fisica.ufc.br}
\affiliation{Centro de Matem\'atica, Computa\c c\~ao e Cogni\c c\~ao (CMCC), Universidade Federal do ABC (UFABC), Av. dos Estados 5001, 09210-580, Santo Andr\'e, S\~ao Paulo, Brazil}

\author{Edilberto O. Silva\,\orcidlink{0000-0002-0297-5747}}
\email[E-mail: ]{edilberto.silva@ufma.br}
\affiliation{Programa de P\'os-Gradua\c{c}\~ao em F\'isica, Universidade Federal do Maranh\~ao, 65085-580 S\~ao Lu\'is, Maranh\~ao, Brazil}

\begin{abstract}
We calculate circular orbits and epicyclic frequencies of charged and spinning test particles around a static ModMax black hole in Lorentz-violating Kalb--Ramond gravity with a logarithmic anisotropic matter source, and we confront the exterior with X-ray timing and horizon-scale imaging. Masses are calibrated by the Keplerian mass $M_K=(1-\alpha)M$ that dynamical measurements determine. At linear order in the particle spin, the Tulczyjew--Dixon condition couples the momentum-velocity difference to the Lorentz force; this electric term drops out of the coordinate-time radial frequency but survives in the azimuthal rate. A positive logarithmic coefficient violates the null energy condition and produces an outer stability boundary, whereas a negative one satisfies all standard energy conditions. In units of $M_K$, the pure Kalb--Ramond exterior keeps the Schwarzschild ISCO and shadow radius, so $\alpha$ acts only through the solid-angle factor $1/(1-\alpha)$ and through the charge and matter terms. A joint Bayesian analysis of the $3:2$ twin-peak QPOs of GRO~J1655$-$40, XTE~J1550$-$564, and GRS~1915$+$105 in a rotating Newman--Janis extension gives no upper bound on $\alpha$; with the measured spins as priors, it prefers $\alpha>0.34$ at 97.5\% probability. We interpret this as a tension with the S2 bound $\alpha\leq0.061$, not as a detection: the preference weakens to $\alpha>0.09$ when the Kerr-based spin priors are broadened. Event Horizon Telescope shadow sizes exclude only near-extremal effective charges at $1\sigma$. Ray-traced thin-disk images show that the lensing and photon rings break the shadow-size degeneracy in $\alpha$: their widths scale with the Lyapunov exponent $\gamma=\pi/\sqrt{1-\alpha}$, a direct target for photon-ring interferometry.
\end{abstract}

\maketitle

\section{Introduction}

Black holes are now probed in the strong-field regime by several independent channels. Gravitational waves from binary coalescences~\cite{GW150914} and horizon-scale images of M87* and Sgr~A*~\cite{EHTM87,EHTSgrA} test the geometry close to the horizon. X-ray spectroscopy and timing of accreting systems probe the same region through the motion of matter~\cite{Bambi2017}. These observations constrain deviations from the Kerr family only when the predictions of alternative geometries are computed for the same observables. Orbital frequencies of test bodies are among the simplest such predictions.

Circular orbits and their small oscillations encode how a compact object's gravitational field acts on matter. The Schwarzschild and Reissner--Nordstr\"om solutions provide the standard vacuum and electrovacuum limits~\cite{Schwarzschild,Reissner,Nordstrom}. The azimuthal frequency measures motion around the center, whereas the radial and vertical frequencies describe perturbations of the orbit. Relativistic epicyclic motion and the circular trajectories of charged particles in electrovacuum have been studied in Refs.~\cite{AlievGaltsov,Pugliese}. The vanishing of the squared radial frequency is particularly informative because it locates a marginally stable circular orbit even when the orbital frequency remains finite.

Quasi-periodic oscillations (QPOs) in X-ray binaries motivate the calculation of these frequencies. The detection of a 450-Hz oscillation in GRO~J1655$-$40, where a 300-Hz oscillation had already been identified, provides a concrete example of a near-commensurate pair~\cite{Strohmayer,RemillardMcClintock}. The relativistic precession model uses the orbital rate and the differences between the orbital and epicyclic rates~\cite{StellaVietri,StellaVietriMorsink}. Resonance models associate selected disk oscillations with orbital and epicyclic rates and use their commensurabilities to select characteristic radii~\cite{AbramowiczKluzniak,Torok}. Combinations of several resonances have been proposed as a way to determine the black-hole spin with high precision when the mass is known~\cite{StuchlikKotrlovaTorok}. The interpretation of a measured peak also depends on how an accretion flow excites a mode and modulates the emitted flux~\cite{AbramowiczFragile,IngramMotta}. A test-particle calculation supplies the underlying dynamical frequencies and the stability domain on which such models can be formulated.

Nonlinear electrodynamics provides one way to modify the electric field and its contribution to the geometry. Early nonlinear extensions include Born--Infeld theory~\cite{BornInfeld} and the Euler--Heisenberg effective action of quantum electrodynamics~\cite{EulerHeisenberg}. A modern overview of nonlinear electrodynamics and its gravitational applications is given in Ref.~\cite{Sorokin2022}. ModMax preserves conformal invariance and electric-magnetic duality, and it reduces to Maxwell electrodynamics when its deformation parameter vanishes~\cite{Bandos2020}. On the static electric branch, the Einstein--ModMax solution has the Reissner--Nordstr\"om radial dependence with a screened squared charge~\cite{FloresAlfonso}. A neutral particle probes the resulting metric. A charged particle also experiences the electric field, which is screened with a different dependence on the conserved electric flux. Electromagnetic waves can propagate on polarization-dependent optical cones in ModMax~\cite{GuzmanHerrera}, so the frequency calculation below concerns massive matter with the stated minimal coupling.

Kalb and Ramond introduced an antisymmetric two-form to describe string interactions~\cite{KalbRamond}. A tensor vacuum expectation value can break local Lorentz symmetry spontaneously~\cite{KosteleckySamuel,AltschulBaileyKostelecky}. In curved spacetime, such backgrounds are described within the gravitational sector of the Standard-Model Extension~\cite{Kostelecky2004}, and experimental bounds on Lorentz violation are reviewed in Ref.~\cite{Mattingly2005}. Static solutions in gravity with a background Kalb--Ramond field and their electrically charged extensions have been derived in Refs.~\cite{Lessa2020,Yang2023,Duan2024}, and the Kalb--Ramond--ModMax family has recently been analyzed through its thermodynamics and observational signatures~\cite{SucuSakalliSaridakis}. We use the metric of the Kalb--Ramond--ModMax solution of Ref.~\cite{Background}, which also includes an environmental term proportional to $\ln(r/|\beta|)/r$. This term belongs to the family of effective matter models commonly described as perfect-fluid dark matter~\cite{Kiselev2003PFDM,LiYang,XuHouWang}. It is related to Kiselev's anisotropic surrounding fluids~\cite{Kiselev2003}, and its imprint on black-hole shadows has been studied in Ref.~\cite{HouXuWang2018}. The source is treated here as anisotropic. For the positive values of $\beta$ used below, its effective energy density is negative (Sec.~\ref{s2}), so we regard it as a phenomenological environment rather than a model of ordinary dark matter. Its logarithmic contribution changes both the inward acceleration and its radial gradient. The Kalb--Ramond parameter changes the large-radius solid angle and fixes the time rescaling needed to compare orbital frequencies at infinity.

The Lorentz force acts at monopole order, while the interaction of intrinsic spin with curvature enters at dipole order. We use the Mathisson--Papapetrou--Dixon equations~\cite{Mathisson,Papapetrou,Dixon,DixonIII} and select the centroid by the Tulczyjew--Dixon condition~\cite{Tulczyjew,EhlersRudolph}. The distinction between momentum and velocity matters for charged bodies, since the Lorentz force changes the momentum already at zero spin. Spinning test particles in Kerr were studied systematically in Ref.~\cite{Semerak1999}. Linear-spin results in Schwarzschild and Kerr provide checks on circular stability~\cite{Jefremov,SuzukiMaeda}, and the spin-induced shift of the innermost stable circular orbit (ISCO) has also been obtained in a gauge-invariant post-Newtonian framework~\cite{Favata2011}. Pole-dipole trajectories of charged and magnetized bodies have been studied in other charged black-hole metrics~\cite{Ladino2023}. Here, we include an electric monopole charge and a gravitational spin dipole, setting the electromagnetic dipole moments and the direct Kalb--Ramond coupling of the particle to zero.

The main contributions of this work are the following. First, we derive the epicyclic frequencies of a charged pole-dipole particle in this exterior and show that the electric correction to the momentum-velocity relation enters the azimuthal rate but drops out of the coordinate-time radial rate. Second, we show that the sign of the logarithmic coefficient controls both the energy conditions and the global structure of stable orbits, including an outer stability edge and a second $3:2$ commensurability. Third, we identify the mass that dynamical measurements determine, the Keplerian mass $M_K=(1-\alpha)M$, and show that in these units the pure Kalb--Ramond exterior has the Schwarzschild ISCO and shadow radius; the parameter $\alpha$ then acts through the solid-angle deficit of the exterior and through the charge and matter terms. Fourth, we confront the inner $3:2$ commensurability with the twin-peak QPOs of three microquasars with dynamical mass measurements~\cite{RemillardMuno2002,BeerPodsiadlowski2002,Orosz2011,Reid2014}, first in the static exterior and then in a rotating extension that is exact in the spin, and we combine the three sources in a joint Bayesian analysis with and without the S2 bound on $\alpha$. Fifth, we confront the exterior with the shadow sizes of Sgr~A* and M87*~\cite{EHTM87,EHTSgrA,EHTSgrAVI,Psaltis2020} and compute ray-traced images of a thin emitting disk~\cite{GrallaHolzWald2019}. We show analytically and numerically that the lensing and photon rings break the shadow-size degeneracy in $\alpha$, because their widths scale with the Lyapunov exponent $\pi/\sqrt{1-\alpha}$. To our knowledge, this combination of charge, spin, Lorentz violation, and a logarithmic environment has not been studied for epicyclic motion, and images of the Kalb--Ramond exterior with the logarithmic environment have so far been computed only without charge and in the metric normalization~\cite{Liang2026}. We use $G=c=1$, with $M$ denoting the length scale in the metric and $M_K$ the Keplerian mass.

This work is organized as follows. Section~\ref{s2} defines the action, derives the exterior fields and the asymptotic clock, and identifies the Keplerian mass. Section~\ref{s3} derives circular trajectories and frequencies for a charged spinless body. Section~\ref{s4} extends the calculation to linear order in aligned spin, and Sec.~\ref{s5} distinguishes a common orbital tilt from a relative spin tilt. Section~\ref{s6} evaluates the stability boundaries, frequency shifts, and $3:2$ commensurabilities, together with their dependence on the Kalb--Ramond parameter, and confronts them with observed QPOs. Section~\ref{s8} extends the exterior to rotating black holes and performs the joint Bayesian analysis. Section~\ref{s9} computes shadows and ray-traced images and compares them with the Event Horizon Telescope. Section~\ref{s7} discusses the physical implications and limitations. Appendix~\ref{checks} gives derivative and limiting-case checks.

\section{Action and background geometry}\label{s2}

We begin by defining the gravitational action and the matter Lagrangian that produce
the static solution of Ref.~\cite{Background}. In units $G=c=1$, with zero cosmological constant, the bulk action is
\begin{align}
 I_{\rm bg}=\frac{1}{16\pi}\int \dd^4 x\sqrt{-g}\,
       \bigl(\mathcal L_{gB}+4\mathcal L_{\rm em}\bigr)+I_{\rm h},
 \label{action_bg}
\end{align}
where $I_{\rm h}$ describes the effective halo, and $\mathcal L_{gB}$ contains the Einstein--Hilbert and Kalb--Ramond terms~\cite{AltschulBaileyKostelecky,Yang2023},
\begin{align}
 \mathcal L_{gB}={}&R+\epsilon B^{\mu\rho}B^\nu{}_\rho R_{\mu\nu}
  -\frac{1}{6}H_{\mu\nu\rho}H^{\mu\nu\rho}-\zeta X,
 \label{Lkr}
\end{align}
with $X={}B_{\mu\nu}B^{\mu\nu}+b^2$. Here, $R_{\mu\nu}$ and $R$ are the Ricci tensor and the Ricci scalar, respectively. The antisymmetric field $B_{\mu\nu}$ has field strength $H_{\mu\nu\rho}=3\nabla_{[\mu}B_{\nu\rho]}$, $\epsilon$ is its curvature coupling, and $b>0$ sets the norm of its vacuum value. The multiplier $\zeta$ imposes $X=0$. The resulting nonzero two-form selects a local plane and breaks particle Lorentz symmetry. The electromagnetic Lagrangian consists of the ModMax term and a coupling to the two-form,
\begin{align}
 \mathcal L_{\rm em}=\mathcal L_{\rm MM}-\frac{\epsilon}{8}\ee^{\lambda_{\rm MM}}
(B^{\mu\nu}F_{\mu\nu})^2 .
 \label{Lem}
\end{align}
The factor $\ee^{\lambda_{\rm MM}}$ multiplying the interaction extends the Maxwell--Kalb--Ramond coupling of Ref.~\cite{Duan2024} to the electric ModMax sector used here. The ModMax Lagrangian is~\cite{Bandos2020,FloresAlfonso}
\begin{align}
 \mathcal L_{\rm MM}=\mathcal S\cosh\lambda_{\rm MM}+\sqrt{\mathcal S^2+\mathcal P^2}\sinh\lambda_{\rm MM}.
 \label{Lmodmax}
\end{align}
The invariants are
\begin{align}
 \mathcal S=-\tfrac14 F_{\mu\nu}F^{\mu\nu}\qquad \text{and} \qquad
 \mathcal P=-\tfrac14 F_{\mu\nu}\widetilde F^{\mu\nu}.
 \label{modmaxinv}
\end{align}
We use $F_{\mu\nu}=2\nabla_{[\mu}A_{\nu]}$ and $\widetilde F^{\mu\nu}=\tfrac12\varepsilon^{\mu\nu\rho\sigma}F_{\rho\sigma}$, with $\varepsilon^{\mu\nu\rho\sigma}$ the spacetime volume tensor. At $\lambda_{\rm MM}=0$, the ModMax term contributes the Gaussian Maxwell Lagrangian $-F_{\mu\nu}F^{\mu\nu}/(16\pi)$ to Eq.~\eqref{action_bg}. The purely electric branch has $\mathcal P=0$, $\mathcal S>0$ for a nonzero electric field, and $\lambda_{\rm MM}\geq0$. On this branch, $\mathcal L_{\rm MM}=\ee^{\lambda_{\rm MM}}\mathcal S$.
The halo is specified at the level of its spherical effective action. We write the spherical metric as $g_{ab}^{(2)}\dd x^a\dd x^b+r(x)^2\dd\Omega_2^2$, with $a,b=0,1$ and $r(x)$ the areal radius. An action for the halo source of Ref.~\cite{Background} in this sector is
\begin{align}
 I_{\rm h}=\frac{\beta}{2}\int \dd^2x\,\frac{\sqrt{-g_{(2)}}}{r(x)} ,
 \label{action_halo}
\end{align}
where $g_{(2)}=\det g_{ab}^{(2)}$. The corresponding spherical matter integrand is $\sqrt{-g}\,\mathcal L_{\rm h}$, with $\mathcal L_{\rm h}=\beta/(8\pi r^3)$. Varying $g_{ab}^{(2)}$ and $r(x)$ gives the mixed stress tensor
\begin{align}
 T^\mu{}_{\nu,{\rm h}}=\frac{\beta}{8\pi r^3}\operatorname{diag}
\left(1,1,-\tfrac12,-\tfrac12\right).
 \label{stress_halo}
\end{align}
Thus, $p_r=-\rho$ and $p_\perp=\rho/2$, with $\rho=-\beta/(8\pi r^3)$. In this sign convention, the positive $\beta$ values used below correspond to a negative effective energy density for the halo source.

The standard energy conditions follow directly from Eq.~\eqref{stress_halo}. Since $\rho+p_r=0$ identically, the radial null direction saturates the null energy condition (NEC). The tangential combinations are $\rho+p_\perp=3\rho/2$ and $\rho+p_r+2p_\perp=\rho$, and the dominant energy condition requires $\rho\geq|p_r|=\rho$ and $\rho\geq|p_\perp|=\rho/2$. For $\beta<0$, we have $\rho>0$, and the source satisfies the null, weak, strong, and dominant energy conditions. For $\beta>0$, we have $\rho<0$ and $\rho+p_\perp<0$, so the NEC is violated in the tangential directions. The branch $\beta>0$ is therefore exotic and is best regarded as an effective description, for instance, of a phantom-like environment~\cite{LiYang}. We keep $\beta>0$ as the reference case because it is the one used in Ref.~\cite{Background} and because it produces the outer stability edge discussed in Sec.~\ref{s6}. We also report results for $\beta<0$, which is the physically conservative choice.

We now turn to the electric and metric fields. We use an areal radius with the static metric written as $-N(r)^2 A(r)\dd t^2+\dd r^2/A(r)+r^2\dd\Omega_2^2$. We also choose $B_{tr}=-B_{rt}=bN(r)/\sqrt{2}$ and $A_\mu\dd x^\mu=-\Phi(r)\dd t$. The two-form then has $X=0$ and $H_{\mu\nu\rho}=0$. The dimensionless Lorentz-violation parameter is $\alpha=\epsilon b^2/2$, with $1-\alpha>0$. For this configuration, $\mathcal L_{\rm em}=(1-\alpha)\ee^{\lambda_{\rm MM}}(\Phi')^2/(2N^2)$. Substitution of the norm constraint and integration over the sphere give, up to a radial boundary term, the reduced bulk action
\begin{align}
 I_{\rm red}=&\frac12\int\dd t\,\dd r\,\bigg\{
 N\left[1-(1-\alpha)(rA)'+\frac{\beta}{r}\right]\nonumber\\
 &+(1-\alpha)\ee^{\lambda_{\rm MM}}\frac{r^2(\Phi')^2}{N}\bigg\}.
 \label{action_red}
\end{align}

Varying $A$ gives $N'=0$. We set $N=1$ by a constant time rescaling and use
\begin{align}
 \dd s^2=-A(r)\dd t^2+\frac{\dd r^2}{A(r)}
   +r^2(\dd\theta^2+\sin^2\theta\,\dd\phi^2).
 \label{metric}
\end{align}
The electric equation gives the conserved flux $Q=-r^2(1-\alpha)\ee^{\lambda_{\rm MM}}\Phi'$. In the gauge $\Phi(\infty)=0$, we find
\begin{align}
 \Phi(r)=\frac{Q\ee^{-\lambda_{\rm MM}}}{(1-\alpha)r}.
 \label{potential}
\end{align}
Varying $N$ and substituting this flux gives
\begin{align}
 (1-\alpha)(rA)'=1+\frac{\beta}{r}-\frac{Q^2\ee^{-\lambda_{\rm MM}}}
{(1-\alpha)r^2}.
 \label{background_radial}
\end{align}
Integrating with the mass parameter $M$ yields the exterior metric function used in the orbital analysis,
\begin{align}
 A(r)=\frac{1}{1-\alpha}-\frac{2M}{r}+\frac{q_{\rm eff}^2}{(1-\alpha)^2r^2}
+\frac{\beta}{(1-\alpha)r}\ln\frac{r}{|\beta|},
 \label{metricfun}
\end{align}
where $q_{\rm eff}^2=Q^2\ee^{-\lambda_{\rm MM}}$. The scale $|\beta|$ in the logarithm fixes the convention for the $1/r$ integration constant. Replacing $\ln(r/|\beta|)$ by $\ln(r/r_s)$ for another scale $r_s$ is equivalent to the shift $M\to M+\beta\ln(|\beta|/r_s)/[2(1-\alpha)]$. Comparisons at fixed $M$ and different $\beta$ therefore include a convention-dependent change of the $1/r$ coefficient, and $\partial M_{\rm eff}/\partial\beta$ diverges logarithmically as $\beta\to0$. Observable statements, such as those in Sec.~\ref{s6}, are expressed through the mass scale inferred for the adopted exterior. The case $\beta=0$ is obtained by continuity. The equation obtained by varying $B_{tr}$ in Eq.~\eqref{action_bg} fixes
\begin{align}
 \zeta=-\frac{\epsilon}{2}\left(A''+\frac{2A'}{r}\right)
+\epsilon\ee^{\lambda_{\rm MM}}(\Phi')^2=\frac{\epsilon\beta}{2(1-\alpha)r^3}.
 \label{KRmultiplier}
\end{align}
The halo therefore enters the equation that enforces the fixed norm. In the absence of the halo, $\zeta=0$. The metric and potential recover the charged Kalb--Ramond exterior at $\beta=\lambda_{\rm MM}=0$ and the Einstein--ModMax exterior at $\alpha=\beta=0$. We work in the connected static exterior $r>r_h$, where $r_h$ is the largest positive zero of $A$.

We close this section with the asymptotic normalization of time and frequency. At large radius, $A(r)\to 1/(1-\alpha)$. The coordinates $T=t/\sqrt{1-\alpha}$ and $\varrho=\sqrt{1-\alpha}\,r$ bring the leading metric to the form
\begin{align}
 \dd s^2\simeq-\dd T^2+\dd\varrho^2+\frac{\varrho^2}{1-\alpha}\dd\Omega_2^2.
 \label{normalization}
\end{align}
A sphere at fixed large proper radius has area $4\pi\varrho^2/(1-\alpha)$. This solid-angle deformation remains after $\partial_T$ has been normalized to unit timelike norm at infinity. The angular frequencies and the specific Killing energy associated with $T$ are
\begin{align}
 \widehat\Omega_i=\sqrt{1-\alpha}\,\Omega_i^{(t)} \qquad \mathrm{and} \qquad
 \widehat{\cE}=\sqrt{1-\alpha}\,\cE.
 \label{frequencyconversion}
\end{align}
The time rescaling cancels in frequency ratios. The parameter $\alpha$ also enters $A(r)$ and $\Phi(r)$, so frequency ratios can still depend on it through the orbital dynamics. The same asymptotic analysis fixes the mass that orbital dynamics measures. For a circular geodesic at large radius, Eq.~\eqref{frequencyconversion} gives
\begin{align}
 \widehat\Omega_\phi^2r^3&=\frac{(1-\alpha)r^2A'}{2}\nonumber\\
 &=(1-\alpha)M+\frac{\beta}{2}\left[1-\ln\frac{r}{|\beta|}\right]-\frac{Q^2\ee^{-\lambda_{\rm MM}}}{(1-\alpha)r},
 \label{keplermass}
\end{align}
so Kepler's third law in the normalized time measures the mass $M_K\equiv(1-\alpha)M$, up to the logarithmic term. We use $M_K$ whenever the model is compared with a measured mass, and we write $\chi=a/M_K$ for the spin of Sec.~\ref{s8}. In these units, the pure Kalb--Ramond function becomes $A=[1-2M_K/r]/(1-\alpha)$, a constant multiple of the Schwarzschild function. Its ISCO lies at $6M_K$, and its shadow has the Schwarzschild angular radius $3\sqrt3\,M_K/D$ (Sec.~\ref{s9}), so neither quantity depends on $\alpha$ once the mass is calibrated dynamically. The logarithmic term requires a separate comment. The dynamical masses of X-ray binaries are inferred from companion orbits at $r_b\sim10^{5}$--$10^{6}M$, where $\ln(r_b/|\beta|)\simeq13$--$17$ for $|\beta|\sim0.1M$. An untruncated halo would then shift the mass measured at $r_b$ by $6|\beta|$--$8|\beta|$ relative to the near-horizon value. Keeping this shift below about 5\% requires $|\beta|\lesssim0.01M$. Larger values of $|\beta|$ are meaningful only for a halo truncated inside the binary orbit, and we indicate which of the two assumptions each result uses.

\section{Charged spinless particles}\label{s3}

\subsection{Radial equation and circular orbits}

For a particle of mass $m$ and charge $q_p$, the worldline action is $I_p=\int\dd w\,\mathcal L_p$, with
\begin{align}
 \mathcal L_p=-m\sqrt{-g_{\mu\nu}x'^\mu x'^\nu}
                   +q_p A_\mu x'^\mu,\qquad
 x'^\mu=\frac{\dd x^\mu}{\dd w}.
 \label{Lprobe}
\end{align}
Here, $w$ is an arbitrary worldline parameter. After varying the trajectory, we choose the proper time $\tau$. The equations then give $u^\nu\nabla_\nu u^\mu=e F^\mu{}_\nu u^\nu$, with $e=q_p/m$ the signed specific charge. Spherical symmetry allows us to restrict the motion to the equatorial plane. The specific conserved energy and angular momentum are
\begin{align}
 \cE=-u_t+e\Phi,\qquad \cJ=u_\phi,\qquad
 \cU=\cE-e\Phi=A u^t.
 \label{chargedconstants}
\end{align}
The normalization $u^2=-1$ gives
\begin{align}
 (u^r)^2=\cR_0(r),\qquad
 \cR_0=\cU^2-A(1+\cJ^2/r^2).
 \label{radialspinless}
\end{align}

At a circular radius $r_c$, one has $\cR_0=\cR_0'=0$, with the derivative taken at fixed $(\cE,\cJ)$. We define $D=2A-rA'$ and $b_c=r e\Phi'$. On the branch $D>0$, the future-directed solution is
\begin{align}
 \cU_c=\left.\frac{2A}{\sqrt{b_c^2+2D}-b_c}\right|_{r_c}.
 \label{Uc}
\end{align}
It yields
\begin{align}
 \cE_c=\cU_c+e\Phi(r_c),\qquad
 \cJ_c^2=\left.\frac{r^3(A'+2e\cU_c\Phi')}{D}\right|_{r_c}.
 \label{Jc}
\end{align}
The solutions used below have $\cJ_c>0$, $\cU_c>0$, $A(r_c)>0$, and $r_c>r_h$. The algebraic condition before division by $D$ is $D\cU_c^2-2A b_c\cU_c-2A^2=0$, evaluated at $r_c$. It can be used to assess charged circular solutions at or inside $D=0$, using $\cJ_c^2=r_c^2(\cU_c^2/A-1)\geq0$. Our results concern the branch in Eq.~\eqref{Uc}.

On a circular orbit, the speed relative to a static observer is $v=r_c\Omega_\phi^{(t)}/\sqrt{A}$, and the corresponding Lorentz factor is $\gamma=\cU_c/\sqrt{A}$. In terms of this speed, radial force balance takes the form
\begin{align}
 v^2=\left.\left(\frac{r A'}{2A}+\frac{e r\Phi'}{\gamma\sqrt{A}}\right)\right|_{r_c}.
 \label{forcebalance}
\end{align}
For $eQ>0$, the electric term is negative. The outward electric force reduces the orbital speed required to balance gravity at a given radius. Charge of either sign contributes to the metric through $Q^2$, whereas reversing the particle charge reverses the Lorentz force.

\subsection{Fundamental frequencies and QPO combinations}

The azimuthal rate is
\begin{align}
 \Omega_\phi^{(t)}=\frac{A(r_c)\cJ_c}{r_c^2\cU_c}.
 \label{omegaphi0}
\end{align}
Expanding the proper-time radial acceleration gives $\ddot{\eta}=\cR_0''(r_c)\eta/2$ for $r=r_c+\eta$. After conversion from proper to coordinate time, the result is
\begin{align}
 (\Omega_r^{(t)})^2
 =-\frac{A(r_c)^2}{2\cU_c^2}
       \left.\frac{\dd^2\cR_0}{\dd r^2}\right|_{r_c,\cE_c,\cJ_c}.
 \label{omegar0}
\end{align}
A radially stable orbit has $\cR_0''<0$. The ISCO is the inner endpoint of the stable band studied here, with $\cR_0''=0$ and stable orbits immediately outside. The logarithmic exterior can also have an outermost stable circular orbit (OSCO), where radial stability is lost with increasing radius.

For a neutral spinless particle, the rates reduce to
\begin{align}
 (\Omega_\phi^{(t)})^2=\frac{A'}{2r}
 \label{neutralphi}
\end{align}
and
\begin{align}
 (\Omega_r^{(t)})^2
 =\frac{AA''}{2}-(A')^2+\frac{3AA'}{2r}.
 \label{neutralr}
\end{align}
The azimuthal rate consequently tests the local radial gradient of the lapse, while the radial rate also probes its curvature. In the spinless problem, the vertical frequency equals the absolute azimuthal rate because the plane of a circular orbit can be rotated freely. For the chosen positive orbital orientation,
\begin{align}
 \widehat\Omega_{\rm per}=\widehat\Omega_\phi-\widehat\Omega_r \qquad \mathrm{and} \qquad
 \widehat\Omega_{\rm nod}=\widehat\Omega_\phi-\widehat\Omega_\theta=0 .
 \label{qpo0}
\end{align}
The signed angle advanced beyond $2\pi$ during one radial period is $2\pi(\widehat\Omega_\phi/\widehat\Omega_r-1)$. It is independent of the time normalization. For example, in the large-radius neutral limit with $\beta=0$, Eqs.~\eqref{neutralphi} and \eqref{neutralr} give $\widehat\Omega_r/\widehat\Omega_\phi\to(1-\alpha)^{-1/2}$. The conical geometry thus contributes $2\pi(\sqrt{1-\alpha}-1)$ to the limiting apsidal shift, which is retrograde for $\alpha>0$. For $\beta>0$, the logarithmic term competes with this effect, and, in the reference model of Sec.~\ref{s6}, the neutral periastron rate changes sign at $r\simeq289M$.

\section{Pole-dipole dynamics of a charged spinning particle}
\label{s4}

\subsection{Equations of motion and momentum-velocity relation}

For a body with an electric monopole charge and zero electromagnetic dipole moments, the equations are
\begin{align}
 \frac{Dp^\mu}{\dd\tau}
 =-\frac12 R^\mu{}_{\nu\rho\sigma}u^\nu S^{\rho\sigma}
   +q_p F^\mu{}_\nu u^\nu ,
 \label{MPDforce}
\end{align}
and
\begin{align}
 \frac{DS^{\mu\nu}}{\dd\tau}=p^\mu u^\nu-p^\nu u^\mu .
 \label{MPDspin}
\end{align}
We use $R^\rho{}_{\sigma\mu\nu}=\partial_\mu\Gamma^\rho_{\nu\sigma}-\partial_\nu\Gamma^\rho_{\mu\sigma}+\cdots$. The Tulczyjew--Dixon condition is
\begin{align}
 p_\mu S^{\mu\nu}=0,\qquad
 m^2=-p_\mu p^\mu,\qquad s^2=\tfrac12 S_{\mu\nu}S^{\mu\nu}.
 \label{TD}
\end{align}
The proper time is defined by $u^2=-1$. The spin magnitude is conserved, and $m$ is conserved through linear order in spin. To see the latter, note that the linear curvature force is orthogonal to $P^\mu=p^\mu/m$. The linear contribution of the Lorentz force to $p_\mu Dp^\mu/\dd\tau$ contracts the antisymmetric $S^{\mu\nu}$ with two copies of $F_{\mu\rho}P^\rho$ and therefore vanishes.

Differentiating $p_\mu S^{\mu\nu}=0$ and normalizing the velocity gives
\begin{align}
 u^\nu=P^\nu+\frac{e}{m}S^{\mu\nu}F_{\mu\rho}P^\rho
          +O(\sigma_M^2).
 \label{hidden}
\end{align}
Here, $\sigma_M=s_{\parallel}/m$ is the signed spin length for the aligned problem, with $s_{\parallel}=\pm s$ the spin projected on the normal defined by the positive azimuthal direction. The first-order momentum-velocity difference is purely electric in this model. The curvature force contributes to this relation at quadratic order. We require $|\sigma_M|/M\ll1$, $|\sigma_M|$ much smaller than the local radius of curvature, and $|e F_{\hat a\hat b}\sigma_M|\ll1$ in the local frame of the momentum. The rest size of the body must also be small compared with the variation scales of the external fields.

For a Killing vector $\xi^\mu$ that leaves the potential invariant, the conserved quantity is
\begin{align}
 C_\xi=p_\mu\xi^\mu+\tfrac12 S^{\mu\nu}\nabla_\mu\xi_\nu
       +q_p A_\mu\xi^\mu .
 \label{killcharge}
\end{align}
Thus, $\cE=-C_{\partial_t}/m$ and $\cJ=C_{\partial_\phi}/m$ are the specific canonical energy and the total specific angular momentum. The part of $\cJ$ arising from the spin depends on the choice of orbital orientation.

\subsection{Aligned equatorial motion}

We choose positive azimuthal motion and take $\sigma_M>0$ for a spin parallel to the orbital angular momentum. We set $U=-P_t$ and $K=P_\phi$. For equatorial motion with the spin normal to the orbital plane, the nonzero independent spin-tensor components are
\begin{align}
 \frac{S^{tr}}{m}=-\frac{\sigma_M K}{r},\qquad
 \frac{S^{r\phi}}{m}=\frac{\sigma_M U}{r},\qquad
 \frac{S^{t\phi}}{m}=\frac{\sigma_M P_r}{r}.
 \label{spincomponents}
\end{align}
The last component contributes when the orbit is radially perturbed. From Eq.~\eqref{killcharge},
\begin{align}
 \cE=U+e\Phi+\frac{\sigma_M A'K}{2r},\qquad
 \cJ=K+\sigma_M U.
 \label{spinningconstants}
\end{align}
Inverting these relations gives $U=\cU-\sigma_M A'\cJ/(2r)$ and $K=\cJ-\sigma_M\cU$ through the retained order, with $\cU=\cE-e\Phi$ as in Eq.~\eqref{chargedconstants}. The mass shell takes the form $(P^r)^2=\cR_s+O(\sigma_M^2)$, with
\begin{align}
 \cR_s={}&\cU^2-A(1+\cJ^2/r^2)
             +\sigma_M\cJ\cU B, \nonumber\\
 B={}&\frac{2A}{r^2}-\frac{A'}{r}.
 \label{radialspin}
\end{align}
The term linear in spin includes the difference between the mechanical and total angular momenta. At fixed $\cE$ and $\cJ$, it persists in flat space, where it is accounted for by $\cJ=K+\sigma_M U$ and where the mechanical momentum obeys the free mass shell.

Substituting Eq.~\eqref{spincomponents} into the momentum-velocity relation gives
\begin{align}
 u^t=\mathcal H\,\frac{U}{A},\qquad
 u^r=\mathcal H P^r,\qquad
 \mathcal H=1-\frac{e\sigma_M\Phi'K}{r}.
 \label{spinvelocity}
\end{align}
The azimuthal component has an additional term,
\begin{align}
 u^\phi=\mathcal H\,\frac{K}{r^2}
               -\frac{e\sigma_M\Phi'}{r}.
 \label{spinvelphi}
\end{align}
All velocities in Eqs.~\eqref{spinvelocity} and \eqref{spinvelphi} are accurate through $O(\sigma_M)$. Since $\mathcal H$ is finite and positive within this approximation, circularity imposes $\cR_s=\cR_s'=0$, and radial marginal stability imposes $\cR_s''=0$. All radial derivatives hold $(\cE,\cJ)$ fixed. The strong-field ISCO is chosen by the same stability criterion as in the spinless case.

\subsection{Equatorial frequency shifts}

The coordinate-time azimuthal frequency is
\begin{align}
 \Omega_{\phi,s}^{(t)}
   =\left.\frac{A}{U r^2}(K-e\sigma_M r\Phi')\right|_{r_c}
      +O(\sigma_M^2).
 \label{omegaphispin}
\end{align}
The last term in parentheses is the explicit electric correction from the momentum-velocity difference. The shared factor $\mathcal H$ in $(u^t,u^r)$ cancels because $(\dd r/\dd t)^2=A^2\cR_s/U^2$ through linear order. The resulting radial rate is
\begin{align}
 (\Omega_{r,s}^{(t)})^2
   =-\left.\frac{A^2}{2U^2}\cR_s''\right|_{r_c,\cE_c,\cJ_c}
         +O(\sigma_M^2).
 \label{omegarspin}
\end{align}
Charge still enters $\cR_s$, $U$, and the circular constants. To obtain the asymptotic rates, we multiply the coordinate-time rates by $\sqrt{1-\alpha}$. Appendix~\ref{checks} gives the derivatives used in the numerical calculation.

For a simple radial stability root, a first-order shift follows from the slope of the squared spinless radial frequency along the circular sequence. More generally, if $Z(r,\sigma_M)=Z_0(r)+\sigma_M Z_1(r)+O(\sigma_M^2)$ and $Z_0(r_0)=0$, then
\begin{align}
 r(\sigma_M)=r_0-\sigma_M\frac{Z_1(r_0)}{Z_0'(r_0)}
                      +O(\sigma_M^2).
 \label{rootshift}
\end{align}
We use this expansion for the ISCO and for the commensurability radii. Close to an ISCO, the squared frequency is the regular quantity. At fixed radius on the stable side, the derivative of $\widehat\Omega_r$ contains $1/(2\widehat\Omega_r)$, which enhances the sensitivity of $\widehat\Omega_{\rm per}$ to spin. The linear expansion of the rate itself requires the change in $\widehat\Omega_r^2$ to be small compared with its positive spinless value.

\section{Tilted spin and vertical motion}
\label{s5}

The spherical symmetry of the metric and of the electric field persists in the aligned-spin problem. Reflection across the equator separates the linearized dynamics about an aligned circular orbit into an even sector, containing radial perturbations, and an odd sector, containing polar displacement and transverse spin. Rotating an entire circular solution, including its spin, through a small angle $i$ gives a nearby circular solution in an inclined plane. Its polar displacement can be written as $\Delta\theta=i\cos(\Omega_{\phi,s}^{(t)}t+\varphi_0)$. This collective tilt has the vertical frequency $\widehat\Omega_{\theta,\mathrm{plane}}=\widehat\Omega_{\phi,s}$ and a zero nodal rate.

There is also motion at a fixed direction of the conserved total angular momentum $\bm{\cJ}$. To see the coupling, let $\hat{\bm n}$ denote the outward radial direction and use the static orthonormal frame. The rotational Killing vector with axis $\hat{\bm n}$ vanishes at the particle, and Eq.~\eqref{killcharge} gives $\bm{\cJ}\cdot\hat{\bm n}=S^{\hat\theta\hat\phi}/m$. For $\bm{\cJ}$ along the polar axis, this implies
\begin{align}
 \Delta\theta=-\frac{\Delta S^{\hat\theta\hat\phi}}{m\cJ}.
 \label{polarj}
\end{align}
A relative tilt can therefore drive vertical motion of the centroid through spin precession, with amplitude proportional to the spin for a fixed tilt angle.

The leading precession rate follows by transporting an infinitesimal rest-frame spin on the charged spinless circular orbit. In the absence of an electromagnetic torque, the spin vector is Fermi--Walker transported at this order. In a comoving spatial triad with radial leg $e_{\hat r}$ and tangential leg $\gamma(v e_{\hat t}+e_{\hat\phi})$, the radial and tangential axes rotate relative to the transported spin at the proper-time rate $\gamma^2 v D/(2r_c\sqrt{A})$. Dividing by $u^t=\gamma/\sqrt{A}$ gives
\begin{align}
 \widehat\Omega_{\rm spin}^{(0)}
 =\widehat\Omega_\phi\left.\frac{\gamma D}{2\sqrt{A}}\right|_{r_c}
 \label{tiltrate}
\end{align}
on the $D>0$ branch. In the neutral Schwarzschild case, this gives $\widehat\Omega_{\rm spin}^{(0)}/\widehat\Omega_\phi=\sqrt{1-3M/r_c}$. For the neutral reference model in Sec.~\ref{s6} at $r_c=8M$, $M\widehat\Omega_{\rm spin}^{(0)}=0.03366$ and $M\widehat\Omega_\phi=0.03696$. The spin rate here is measured in the local orbital triad, expressed in the time $T$. Relative to the static frame, the spin therefore precesses at $\widehat\Omega_\phi-\widehat\Omega_{\rm spin}^{(0)}$, which is $0.00330/M$ in this example.

At finite spin, the relative-tilt spectrum can be obtained by linearizing Eqs.~\eqref{MPDforce}--\eqref{TD} about the aligned orbit. In independent coordinates $z^a$ on the constrained state space, if $\dd z^a/\dd t=f^a(z)$, then
\begin{align}
 \frac{\dd \eta^a}{\dd t}
 =\left.\frac{\partial f^a}{\partial z^b}\right|_{z_c(t)}\eta^b.
 \label{variational}
\end{align}
One may remove the collective tilt by fixing the direction of $\bm{\cJ}$. The equatorial numerical results below use the even sector and Eq.~\eqref{omegarspin}. Equation~\eqref{tiltrate} gives the leading transport rate for relative tilt. Corrections to that rate at finite spin and the excitation of a vertical QPO require a calculation of the coupled odd sector and a model for the emitting matter.

\section{Numerical frequency map}
\label{s6}

\begin{figure}[t]
\centering
\includegraphics[width=\columnwidth]{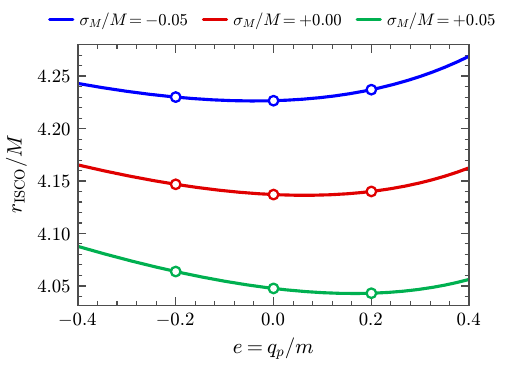}
\caption{Inner radial stability boundary (ISCO) versus specific charge $e=q_p/m$ for the reference exterior of Eq.~\eqref{benchmark}, for antiparallel ($\sigma_M<0$), zero, and parallel ($\sigma_M>0$) spin. The curves retain terms through linear order in spin. Open circles mark the entries of Table~\ref{Tisco}. Positive $e$ has the same sign as the black-hole charge, so the electric force is repulsive.}
\label{Fisco}
\end{figure}

We use the reference parameters
\begin{align}
 \begin{gathered}
 \alpha=0.10,\qquad \beta/M=0.10,\qquad Q/M=0.50,\\
 \lambda_{\rm MM}=0.10 .
 \end{gathered}
 \label{benchmark}
\end{align}
The value $Q/M=0.50$ is a reference value chosen to make the charge effects clearly visible. Astrophysical black holes are expected to be nearly neutral, since a net charge is rapidly neutralized by the surrounding plasma. The confrontation with data in Secs.~\ref{sec:qpo}--\ref{s9} therefore treats the charge as a free parameter and favors small values. The outer event horizon is at $r_h/M=1.35379$. For each specific charge $e$, we solve the spinless circular sequence and compute its first-order spin correction by differentiating $\cR_s=\cR_s'=0$ at fixed radius. We then use Eq.~\eqref{rootshift} to shift the marginal-stability and resonance roots consistently in spin. Table~\ref{Tisco} and Fig.~\ref{Fisco} show the resulting inner stability edge. The spinning entries in Tables~\ref{Tisco}--\ref{Tresonance} are the strictly linear expansions. Solving the truncated conditions directly at $|\sigma_M|=0.05M$ changes $r_{\rm ISCO}$ and $r_{3:2}$ by at most $3\times10^{-3}M$ and the rates by at most $6\times10^{-5}/M$, which sets the size of the neglected $O(\sigma_M^2)$ terms.

\begin{table}[t]
\caption{ISCO radii and conserved specific quantities for Eq.~\eqref{benchmark}. The energy is normalized to the asymptotic time $T$. Positive spin is parallel to the orbital angular momentum.}
\label{Tisco}
\begin{ruledtabular}
\begin{tabular}{ccccc}
$e$ & $\sigma_M/M$ & $r_{\rm ISCO}/M$ & $\widehat{\cE}_{\rm ISCO}$ & $\cJ_{\rm ISCO}/M$\\
\hline
$-0.20$ & $-0.05$ & 4.23001 & 0.94109 & 2.54013\\
$-0.20$ & $0$     & 4.14687 & 0.93980 & 2.56564\\
$-0.20$ & $+0.05$ & 4.06373 & 0.93851 & 2.59115\\
$0$     & $-0.05$ & 4.22657 & 0.94855 & 2.38832\\
$0$     & $0$     & 4.13709 & 0.94728 & 2.41291\\
$0$     & $+0.05$ & 4.04762 & 0.94602 & 2.43749\\
$+0.20$ & $-0.05$ & 4.23708 & 0.95623 & 2.23141\\
$+0.20$ & $0$     & 4.14006 & 0.95501 & 2.25523\\
$+0.20$ & $+0.05$ & 4.04304 & 0.95380 & 2.27906
\end{tabular}
\end{ruledtabular}
\end{table}

For neutral bodies, the ISCO lies at $4.13709M$. Parallel spin with $\sigma_M=0.05M$ moves the inner edge inward by about $0.0895M$, and reversing the spin moves it outward by the same amount at this order. The effect of spin on the stability edge exceeds the change across the spinless charge curve in the displayed charge interval. The spinless charge dependence itself has a shallow minimum, near $e\simeq0.065$, where $r_{\rm ISCO}=4.1364M$. The three curves in Fig.~\ref{Fisco} are not exactly parallel. The spin shift of the ISCO grows from $-0.0831M$ at $e=-0.20$ to $-0.0970M$ at $e=+0.20$ (Table~\ref{Tisco}), so the minimum moves with the spin, from $e\simeq-0.04$ for $\sigma_M/M=-0.05$ to $e\simeq0.17$ for $\sigma_M/M=+0.05$. This drift is the visible signature of the spin-charge cross term in the pole-dipole dynamics. The electric force changes the orbital energy and angular momentum appreciably, but its effect on marginal stability also depends on the radial derivative of the force and on the adjustment of the circular speed.

\begin{table}[t]
\caption{Asymptotically normalized frequencies at $r_c=8M$ for Eq.~\eqref{benchmark}. Entries are angular frequencies multiplied by $M$.}
\label{Tfreq}
\begin{ruledtabular}
\begin{tabular}{ccccc}
$e$ & $\sigma_M/M$ & $M\widehat\Omega_\phi$ & $M\widehat\Omega_r$ & $M\widehat\Omega_{\rm per}$\\
\hline
$-0.20$ & $-0.05$ & 0.03918 & 0.02783 & 0.01134\\
$-0.20$ & $0$     & 0.03906 & 0.02802 & 0.01104\\
$-0.20$ & $+0.05$ & 0.03895 & 0.02821 & 0.01074\\
$0$     & $-0.05$ & 0.03707 & 0.02628 & 0.01080\\
$0$     & $0$     & 0.03696 & 0.02648 & 0.01048\\
$0$     & $+0.05$ & 0.03685 & 0.02668 & 0.01017\\
$+0.20$ & $-0.05$ & 0.03481 & 0.02452 & 0.01028\\
$+0.20$ & $0$     & 0.03470 & 0.02474 & 0.00996\\
$+0.20$ & $+0.05$ & 0.03460 & 0.02495 & 0.00964
\end{tabular}
\end{ruledtabular}
\end{table}

\begin{figure*}[t]
\centering
\includegraphics[width=\textwidth]{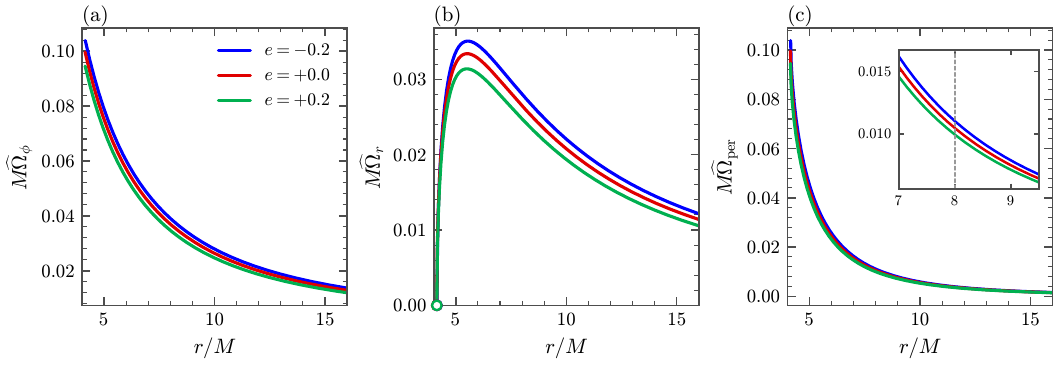}
\caption{Spinless (a) azimuthal, (b) radial, and (c) periastron frequencies from the inner stable edge to $16M$. The different charges primarily change the orbital and radial rates together, and the radial rate tends to zero at each inner edge [open circles in panel (b)]. The inset in panel (c) magnifies the periastron rates around $r_c=8M$, the radius used in Table~\ref{Tfreq}.}
\label{Ffrequencies}
\end{figure*}

Table~\ref{Tfreq} and Figs.~\ref{Ffrequencies}(a) and \ref{Ffrequencies}(b) show that changing $e$ from $-0.20$ to $+0.20$ lowers both the azimuthal and radial rates at $8M$ by roughly 11\%--12\% for spinless bodies. Since $Q>0$, a positive specific charge feels a repulsive electric force that partly offsets gravity, so the orbit needs a lower angular velocity at the same radius. The radial rate in Fig.~\ref{Ffrequencies}(b) vanishes at the ISCO, reaches a maximum near $5.5M$, and then decreases. This maximum is the highest radial epicyclic rate that the exterior supports, and the $3:2$ commensurability lies outside it, where $\widehat\Omega_r$ decreases with radius. In Fig.~\ref{Ffrequencies}(c), the periastron curves nearly coincide because these two shifts largely cancel in the difference; the inset resolves the ordering near $8M$. Close to the ISCO, the ordering of the radial curves also depends on the location of the inner edge for each charge. Parallel spin decreases the azimuthal rate and increases the radial rate at $8M$. Both contributions therefore lower $\widehat\Omega_{\rm per}$. At $8M$, a neutral body with $\sigma_M=0.05M$ has shifts of about $-0.29\%$ in the azimuthal rate and $-2.96\%$ in the periastron rate. The periastron rate responds more strongly because it is a smaller difference and the two shifts reinforce each other.

To restore units, we write $M=G M_{\rm scale}/c^2$ for the metric length scale and $\bar\Omega_i=M\widehat\Omega_i$ for the dimensionless rate. The cyclic frequency is
\begin{align}
 \nu_i=\frac{c^3}{2\pi G M_{\rm scale}}\bar\Omega_i .
 \label{Hzconversion}
\end{align}
The mass scale in this conversion is the metric parameter $M$. A conical metric with a logarithmic $1/r$ tail falls outside the standard asymptotically flat ADM mass prescription, and a dynamical measurement instead determines the Keplerian mass $M_K=(1-\alpha)M$ of Eq.~\eqref{keplermass}. Section~\ref{sec:qpo} and the following sections therefore use $M_K$ whenever the model is compared with data.

\subsection{Spin shifts and the \texorpdfstring{$3:2$}{3:2} frequency ratio}

\begin{figure*}[t]
\centering
\includegraphics[width=0.83\textwidth]{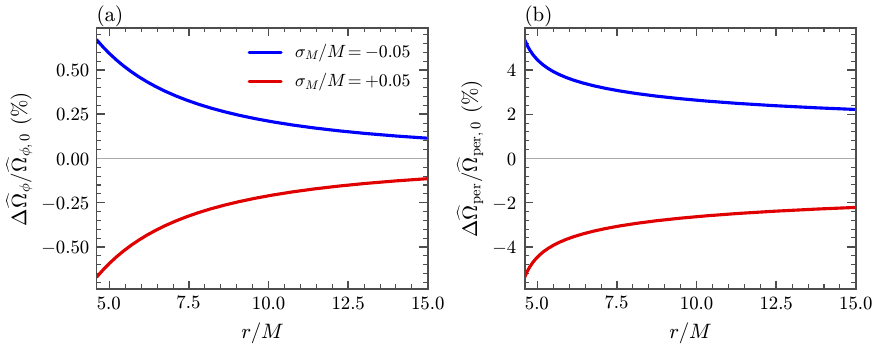}
\caption{Fractional (a) azimuthal and (b) periastron shifts, $\Delta\widehat\Omega/\widehat\Omega_0$, for neutral bodies with $\sigma_M/M=\pm0.05$ relative to the spinless sequence at the same radius, for the reference exterior. The curves start at $4.6M$, outside both spin-shifted ISCOs. The thin horizontal line marks zero shift.}
\label{Fspinshift}
\end{figure*}

Figure~\ref{Fspinshift} compares the fractional azimuthal and periastron shifts at common radii on the stable part of all three neutral sequences. Over the plotted interval, the azimuthal shift in Fig.~\ref{Fspinshift}(a) stays below one percent in magnitude, while the periastron shift in Fig.~\ref{Fspinshift}(b) reaches about five percent at its inner end. The amplification is consistent with the increase in radial-frequency sensitivity as $\widehat\Omega_r$ decreases toward the ISCO. The two curves in each panel are mirror images because the shifts are linear in $\sigma_M$. Antiparallel spin raises the azimuthal rate, and parallel spin lowers it, as in Schwarzschild, where the fractional shift is $-\tfrac32\sigma_M\Omega_K$ at linear order. The azimuthal shift decreases from $0.65\%$ at $4.6M$ to $0.11\%$ at $15M$, a factor of 5.9 that matches the $r^{-3/2}$ scaling of the spin-orbit coupling. The periastron shift decays more slowly, from about $5\%$ to $2.2\%$, because the periastron rate itself decreases faster than the azimuthal rate.

We evaluate the innermost stable commensurability defined by
\begin{align}
 4\widehat\Omega_\phi^2-9\widehat\Omega_r^2=0,\qquad
 \widehat\Omega_\phi>0,\quad \widehat\Omega_r>0 .
 \label{resonancecondition}
\end{align}
A spinless orbit has $\widehat\Omega_\theta=\widehat\Omega_\phi$, so in that case this is also a vertical-to-radial $3:2$ ratio. The equation selects a kinematic commensurability. The excitation, coupling, and radiative visibility of the modes depend on the accretion flow~\cite{Torok,IngramMotta}. Table~\ref{Tresonance} uses Eq.~\eqref{rootshift} and evaluates the rates at the shifted radius to the same order. In the neutral spinless case, $r_{3:2}/M=7.10741$ and $(M\widehat\Omega_\phi,M\widehat\Omega_r)=(0.04420,0.02947)$. For example, if $M_{\rm scale}=10M_\odot$, these dimensionless rates correspond to about 143 and 95~Hz. Parallel spin shifts the radius inward and raises both rates evaluated there. This increase differs from the azimuthal response at fixed radius because the frequency pair is now evaluated on a smaller orbit.

\begin{table}[t]
\caption{Innermost stable $3:2$ commensurability for Eq.~\eqref{benchmark}. The difference from an exact $3:2$ ratio in the displayed values is due to rounding.}
\label{Tresonance}
\begin{ruledtabular}
\begin{tabular}{ccccc}
$e$ & $\sigma_M/M$ & $r_{3:2}/M$ & $M\widehat\Omega_\phi$ & $M\widehat\Omega_r$\\
\hline
$-0.20$ & $-0.05$ & 7.23146 & 0.04559 & 0.03039\\
$-0.20$ & $0$     & 7.10003 & 0.04672 & 0.03115\\
$-0.20$ & $+0.05$ & 6.96860 & 0.04786 & 0.03191\\
$0$     & $-0.05$ & 7.25248 & 0.04299 & 0.02866\\
$0$     & $0$     & 7.10741 & 0.04420 & 0.02947\\
$0$     & $+0.05$ & 6.96233 & 0.04541 & 0.03027\\
$+0.20$ & $-0.05$ & 7.31748 & 0.03987 & 0.02658\\
$+0.20$ & $0$     & 7.15576 & 0.04114 & 0.02742\\
$+0.20$ & $+0.05$ & 6.99404 & 0.04241 & 0.02827
\end{tabular}
\end{ruledtabular}
\end{table}

\subsection{Environmental dependence and outer stability}

\begin{figure}[t]
\centering
\includegraphics[width=\columnwidth]{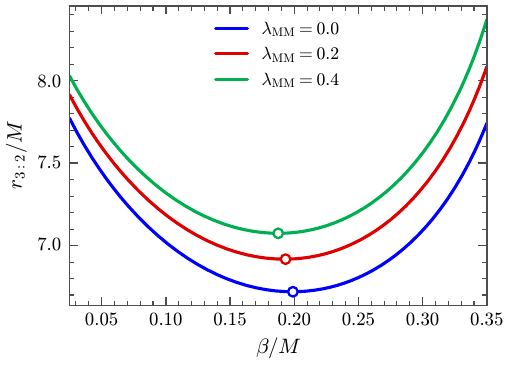}
\caption{Radius of the innermost stable $3:2$ commensurability, Eq.~\eqref{resonancecondition}, versus the logarithmic coefficient $\beta$ for neutral spinless particles at $\alpha=0.10$ and $Q/M=0.50$, for three values of $\lambda_{\rm MM}$. Open circles mark the minimum of each curve. For some parameters, an additional root occurs at a larger radius (Fig.~\ref{Fstructure}).}
\label{Fresonance}
\end{figure}

In Fig.~\ref{Fresonance}, increasing $\lambda_{\rm MM}$ raises the inner commensurability radius across the displayed positive-$\beta$ interval, consistent with the decrease of the squared metric charge. The dependence on $\beta$ is nonmonotonic, with a minimum around $\beta/M=0.2$. The gradient of the matter term contains $1-\ln(r/|\beta|)$, whereas the combination of derivatives in Eq.~\eqref{neutralr} contains a different logarithmic coefficient. Their competition changes the ratio across the scan. The minima, at $r_{3:2}\simeq6.7M$--$7.1M$, mark the smallest commensurability radius, and hence the highest $3:2$ frequency, that the exterior can produce at the given $\alpha$ and $Q$.

For $\beta>0$, the logarithmic term also affects the global structure of stable orbits. We define $L=\ln(r/\beta)$. At large radius, the neutral rates behave as
\begin{align}
 \widehat\Omega_\phi^2\simeq\frac{(1-\alpha)M+\tfrac{\beta}{2}(1-L)}{r^3}
 \label{farphi}
\end{align}
and
\begin{align}
 \widehat\Omega_r^2\simeq\frac{M-\tfrac{\beta}{2(1-\alpha)}L}{r^3}.
 \label{farrad}
\end{align}
Subleading terms are of order $r^{-4}$, with at most quadratic powers of the logarithm. The radial rate can reach zero while the azimuthal rate is still positive. The leading estimate is $r_{\rm OSCO}\simeq\beta\exp(2(1-\alpha)M/\beta)$ when this radius lies in the far region. The frequency ratio rises again as the OSCO is approached on the inside. Consequently, the reference neutral spinless sequence has a second $3:2$ root at $r/M\simeq3.37\times10^6$, below its outer stability edge at $r/M\simeq6.57\times10^6$. For $\beta/M=0.35$, with the remaining reference parameters fixed, the two roots are at approximately $7.92M$ and $27.81M$. The position of the outer solution depends sensitively on the continuation of the matter profile. A truncated or matched exterior can change this outer structure. The roots reported in Table~\ref{Tresonance} and Fig.~\ref{Fresonance} are the inner solutions. For $\beta<0$, Eq.~\eqref{farrad} gives $\widehat\Omega_r^2>0$ at large radius, and no OSCO exists. With $\beta/M=-0.10$ and the other reference parameters, the horizon lies at $1.971M$, the ISCO at $5.867M$, and the inner $3:2$ root at $9.840M$, with $M\widehat\Omega_\phi=0.03326$ there. The energy-condition-preserving branch thus moves the inner frequencies toward their Schwarzschild values.

\begin{figure}[t]
\centering
\includegraphics[width=\columnwidth]{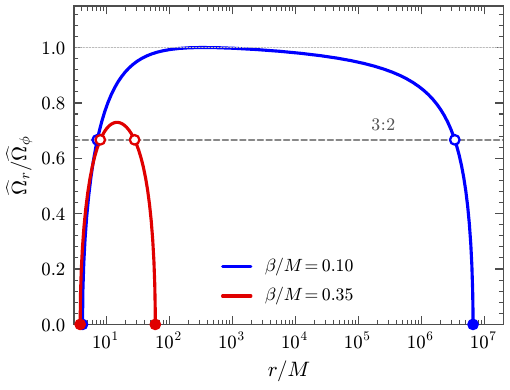}
\caption{Ratio of the radial to the azimuthal frequency for neutral spinless particles across the whole stable band, for $\alpha=0.10$, $Q/M=0.50$, $\lambda_{\rm MM}=0.10$, and two values of $\beta$. Filled circles mark the ISCO and OSCO, and open circles the $3:2$ commensurabilities (dashed line). The dotted line marks $\widehat\Omega_r=\widehat\Omega_\phi$, beyond which the periastron rate is negative.}
\label{Fstructure}
\end{figure}

Figure~\ref{Fstructure} displays this global structure through the ratio $\widehat\Omega_r/\widehat\Omega_\phi$, which vanishes at both stability edges and equals $2/3$ at each commensurability. For $\beta/M=0.35$, the entire stable band, $3.80M<r<59.2M$, lies in the strong-field region, and both $3:2$ roots are close to the compact object. For $\beta/M=0.10$, the ratio stays near unity over several decades of radius. It exceeds unity beyond $r\simeq289M$, where the periastron rate changes sign, and falls to zero only at $r\simeq6.57\times10^6M$. The outer root is therefore a property of the far continuation of the matter profile rather than of the near-horizon geometry.

\subsection{Dependence on the Kalb--Ramond parameter}

\begin{figure*}[t]
\centering
\includegraphics[width=\textwidth]{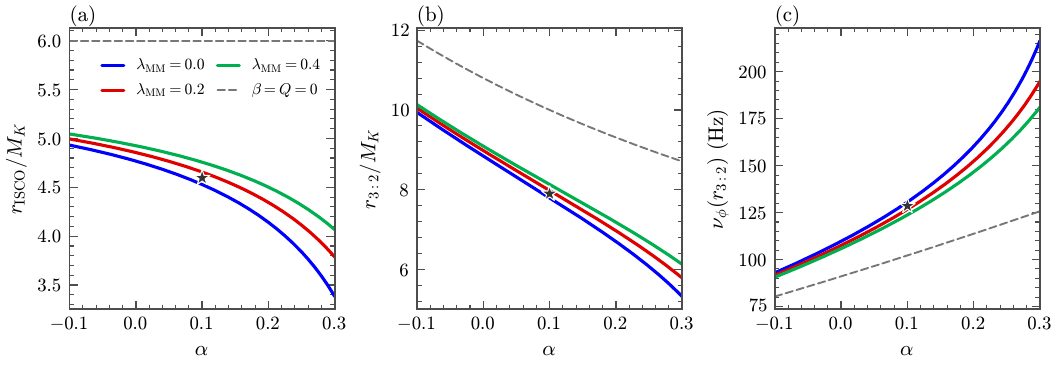}
\caption{Dependence on the Kalb--Ramond parameter for neutral spinless particles at $\beta/M=0.10$ and $Q/M=0.50$, in units of the Keplerian mass $M_K=(1-\alpha)M$: (a) ISCO radius, (b) inner $3:2$ commensurability radius, and (c) azimuthal frequency at that radius for $M_K=10M_\odot$. Dashed gray curves show the pure Kalb--Ramond exterior ($\beta=Q=0$), and stars mark the reference parameters of Eq.~\eqref{benchmark}.}
\label{Falpha}
\end{figure*}

All previous results use $\alpha=0.10$. Figure~\ref{Falpha} varies $\alpha$ for neutral spinless particles with $\beta/M=0.10$ and $Q/M=0.50$, with radii and frequencies expressed in the Keplerian mass $M_K$ of Eq.~\eqref{keplermass}. Dashed gray curves show the pure Kalb--Ramond exterior. Its ISCO stays at $6M_K$ for every $\alpha$ [Fig.~\ref{Falpha}(a)], because the time normalization and the mass calibration absorb the constant factor $1/(1-\alpha)$ in $A$. The epicyclic ratio does not absorb it. For $\beta=Q=0$,
\begin{align}
 \frac{\widehat\Omega_r^2}{\widehat\Omega_\phi^2}=\frac{1}{1-\alpha}\left(1-\frac{6M_K}{r}\right),
 \label{KRratio}
\end{align}
where the prefactor is the solid-angle excess of Eq.~\eqref{normalization}. The inner $3:2$ radius is therefore $r_{3:2}=6M_K/[1-4(1-\alpha)/9]$, which moves from $10.8M_K$ at $\alpha=0$ to $8.71M_K$ at $\alpha=0.30$ [Fig.~\ref{Falpha}(b)]. The charge and matter terms add to this trend, because their coefficients in Eq.~\eqref{metricfun} grow as $(1-\alpha)^{-2}$ and $(1-\alpha)^{-1}$ in units of $M$. For $\lambda_{\rm MM}=0$, increasing $\alpha$ from 0 to 0.30 moves the ISCO from $4.77M_K$ to $3.38M_K$ and the inner $3:2$ radius from $8.84M_K$ to $5.32M_K$. For $M_K=10M_\odot$, the azimuthal frequency at that radius rises from 110~Hz to 217~Hz [Fig.~\ref{Falpha}(c)], compared with a rise from 91~Hz to 126~Hz in the pure Kalb--Ramond exterior. The separation between the $\lambda_{\rm MM}$ curves also grows with $\alpha$. A frequency fit that fixes $\alpha=0$ would therefore absorb a Lorentz-violating background into the inferred charge and environment, even when the mass is known.

\subsection{Confrontation with microquasar QPOs}
\label{sec:qpo}

Three black-hole X-ray binaries show twin high-frequency QPOs in a $3:2$ ratio and have dynamical mass estimates (Table~\ref{Tqpo}). In the epicyclic-resonance interpretation adopted here, the upper and lower peaks are identified with $\widehat\Omega_\phi/2\pi$ and $\widehat\Omega_r/2\pi$ at the inner commensurability radius. We do not test the relativistic precession model~\cite{StellaVietri,StellaVietriMorsink}, in which the upper and lower peaks are the azimuthal and periastron frequencies at the same radius, and a third, low-frequency QPO fixes the nodal precession. Equation~\eqref{KRratio} shows that $\alpha$ changes the periastron frequency at every radius, so that model would also be sensitive to the Kalb--Ramond background. However, it requires the nodal frequency of the rotating exterior and a third QPO, and we leave it to future work. Equation~\eqref{Hzconversion} fixes the dimensionless rate that the model must reproduce,
\begin{align}
 \bar\Omega_{\rm req}=\frac{2\pi G M_{\rm dyn}}{c^3}\,\nu_U ,
 \label{omegareq}
\end{align}
where $M_{\rm dyn}$ is the measured dynamical mass, with an uncertainty obtained by adding the relative errors of $\nu_U$ and $M_{\rm dyn}$ in quadrature. Since $M_{\rm dyn}=M_K$, the model rate to be compared with $\bar\Omega_{\rm req}$ is $M_K\widehat\Omega_\phi=(1-\alpha)M\widehat\Omega_\phi$ [Eq.~\eqref{keplermass}]. The required values are $0.0752\pm0.0042$, $0.0777\pm0.0053$, and $0.0645\pm0.0099$, whereas a Schwarzschild black hole gives $(5/54)^{3/2}=0.0282$ and the reference model of Eq.~\eqref{benchmark} gives $0.0398$. This mismatch for nonrotating black holes reflects the well-known result that the $3:2$ epicyclic resonance requires a spinning Kerr black hole for these sources~\cite{AbramowiczKluzniak,Torok,RemillardMuno2002}.

\begin{table}[t]
\caption{Twin-peak QPOs and dynamical masses of the microquasars used in Sec.~\ref{sec:qpo}, and the dimensionless azimuthal rate required by Eq.~\eqref{omegareq}. Frequencies are from Refs.~\cite{RemillardMuno2002,RemillardMcClintock} and masses from Refs.~\cite{BeerPodsiadlowski2002,Orosz2011,Reid2014}. The frequency uncertainty is taken as $\pm3$~Hz.}
\label{Tqpo}
\begin{ruledtabular}
\begin{tabular}{lcccc}
Source & $\nu_U$ (Hz) & $\nu_L$ (Hz) & $M_{\rm dyn}/M_\odot$ & $\bar\Omega_{\rm req}$\\
\hline
GRO~J1655$-$40 & 450 & 300 & $5.4\pm0.3$ & $0.0752(42)$\\
XTE~J1550$-$564 & 276 & 184 & $9.10\pm0.61$ & $0.0777(53)$\\
GRS~1915$+$105 & 168 & 113 & $12.4^{+2.0}_{-1.8}$ & $0.0645(99)$
\end{tabular}
\end{ruledtabular}
\end{table}

\begin{figure*}[t]
\centering
\includegraphics[width=\textwidth]{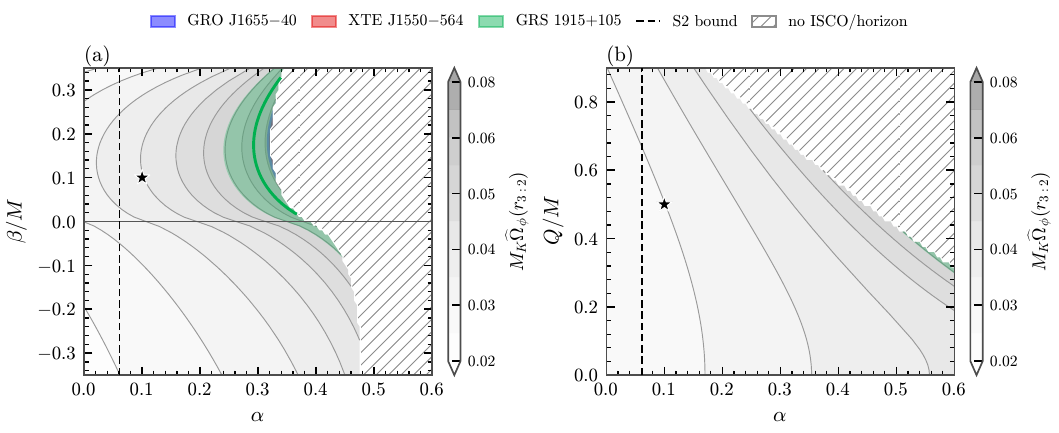}
\caption{Inner $3:2$ rate $M_K\widehat\Omega_\phi$ of neutral spinless particles (gray scale and contours) in (a) the $(\alpha,\beta)$ plane at $Q/M=0.50$ and (b) the $(\alpha,Q)$ plane at $\beta/M=-0.10$, both with $\lambda_{\rm MM}=0.10$. Colored bands show the $1\sigma$ regions required by the sources of Table~\ref{Tqpo}, and solid colored lines their central values. The vertical dashed line marks the upper bound on $\alpha$ from the S2 orbit~\cite{Junior2024}. Hatched regions have no horizon or no ISCO. Stars mark the reference parameters, and the region $\beta<0$ in panel (a) satisfies the standard energy conditions. Values $|\beta|>0.01M$ assume a halo truncated inside the binary orbit.}
\label{Fqpo}
\end{figure*}

Figure~\ref{Fqpo} maps the inner $3:2$ rate $M_K\widehat\Omega_\phi$ of neutral spinless particles over the $(\alpha,\beta)$ plane at $Q/M=0.50$ [panel (a)] and over the $(\alpha,Q)$ plane at $\beta/M=-0.10$ [panel (b)], with $\lambda_{\rm MM}=0.10$. Values $|\beta|>0.01M$ in this figure presuppose a halo truncated inside the binary orbit (Sec.~\ref{s2}). The colored bands are the $1\sigma$ regions of each source. The rate grows with $\alpha$ but saturates where the horizon or the ISCO disappears [gray regions]. Along $\beta/M=0.10$, it reaches at most $0.071$, at $\alpha\simeq0.33$, so GRO~J1655$-$40 and XTE~J1550$-$564 are reached only at the edge of their $1\sigma$ bands, next to the boundary of the black-hole region. GRS~1915$+$105 is reproduced for $0.24\lesssim\alpha\lesssim0.45$, mostly with $\beta>0$. Along the energy-condition-preserving line $\beta/M=-0.10$, the rate never exceeds $0.053$, and panel (b) shows that charge does not change this conclusion: a common fit has $\chi^2_{\rm min}\simeq32$ for three data points. In the static exterior, the pairs therefore require $\alpha\gtrsim0.25$, a near-extremal geometry, and the exotic branch $\beta>0$.

The Kalb--Ramond parameter has been bounded independently. For the uncharged Kalb--Ramond metric, the periastron precession of S2 gives $-0.185\leq\alpha\leq0.061$, the shadows observed by the Event Horizon Telescope give $-0.070<\alpha<0.190$, and gyroscope precession in the Solar System gives $|\alpha|\lesssim6\times10^{-12}$~\cite{Junior2024}. The S2 bound is robust to the mass calibration. For $A=(1-2M_K/r)/(1-\alpha)$, the Binet equation of a timelike orbit reads $u''+u/(1-\alpha)=M_K/[(1-\alpha)\mathcal J^2]+3M_Ku^2/(1-\alpha)$, with $u=1/r$, so the periapsis advances by $2\pi(\sqrt{1-\alpha}-1)\simeq-\pi\alpha$ per orbit at Newtonian order, independently of the mass. The shadow bound is not robust: in units of $M_K$, the pure Kalb--Ramond shadow coincides with that of Schwarzschild (Sec.~\ref{s9}). We therefore keep the S2 bound and drop the shadow bound from Fig.~\ref{Fqpo}. The S2 bound lies well below the values of $\alpha$ required by the static exterior. Within the present static model, the observed $3:2$ pairs therefore cannot be attributed to the Kalb--Ramond background. Section~\ref{s8} adds rotation and repeats the analysis.

\section{Rotating extension and the \texorpdfstring{$3:2$}{3:2} QPOs}
\label{s8}

Section~\ref{sec:qpo} shows that the static exterior cannot reproduce the observed $3:2$ pairs with values of $\alpha$ allowed by the S2 orbit. In general relativity, the same pairs are interpreted in terms of rotating black holes~\cite{AbramowiczKluzniak,Torok,RemillardMuno2002}. We therefore add rotation to the exterior and ask whether the pairs can be reproduced with $\alpha$ inside the published bounds and with spins compatible with independent measurements.

A slow-rotation expansion is not adequate here. The measured spins of these sources range from $a/M\simeq0.3$ to above $0.98$~\cite{Shafee2006,Steiner2011,McClintock2006}. Already in Kerr, the linear expansion $r_{\rm ISCO}\simeq6M-4\sqrt{2/3}\,a$ gives $3.71M$ at $a=0.7M$, whereas the exact value is $3.39M$, and the epicyclic frequencies contain $O(a^2/r^2)$ terms of comparable size near the $3:2$ radius. We therefore use a rotating metric that is exact in $a$, obtained from the static function $A(r)$ of Eq.~\eqref{metricfun} by the Newman--Janis algorithm in the form given by Azreg-A\"{\i}nou, which avoids complexification~\cite{NewmanJanis,AzregAinou2014}. In Boyer--Lindquist coordinates,
\begin{align}
 \dd s^2={}&-\frac{\Delta-a^2\sin^2\theta}{\Sigma}\dd t^2
 -\frac{2a\sin^2\theta\,(r^2+a^2-\Delta)}{\Sigma}\dd t\,\dd\phi\nonumber\\
 &+\frac{\Sigma}{\Delta}\dd r^2+\Sigma\,\dd\theta^2\nonumber\\
 &+\frac{\sin^2\theta}{\Sigma}\Big[(r^2+a^2)^2-\Delta a^2\sin^2\theta\Big]\dd\phi^2,
 \label{rotmetric}
\end{align}
with $\Delta=r^2A(r)+a^2$ and $\Sigma=r^2+a^2\cos^2\theta$. Equation~\eqref{rotmetric} reduces to Kerr for $\alpha=\beta=Q=0$ and to Eq.~\eqref{metric} for $a=0$. The same construction has been used for rotating Kalb--Ramond black holes~\cite{KumarGhoshWang2020} and for rotating black holes in perfect-fluid dark matter~\cite{XuHouWang}. It is not guaranteed to solve the field equations of Sec.~\ref{s2} with a rotating two-form and halo, so the results of this section should be read as a phenomenological model of rotation rather than as an exact solution of the theory. We restrict this section to neutral spinless particles.

For equatorial circular orbits, the prograde angular velocity, energy, and angular momentum follow from the metric components at $\theta=\pi/2$,
\begin{align}
 \Omega_\phi^{(t)}=\frac{-g_{t\phi}'+\sqrt{(g_{t\phi}')^2-g_{tt}'g_{\phi\phi}'}}{g_{\phi\phi}'},
 \label{rotomega}
\end{align}
with $\cE=-(g_{tt}+g_{t\phi}\Omega_\phi^{(t)})u^t$, $\cJ=(g_{t\phi}+g_{\phi\phi}\Omega_\phi^{(t)})u^t$, and $(u^t)^{-2}=-g_{tt}-2g_{t\phi}\Omega_\phi^{(t)}-g_{\phi\phi}(\Omega_\phi^{(t)})^2$. With $\mathcal V=g^{tt}\cE^2-2g^{t\phi}\cE\cJ+g^{\phi\phi}\cJ^2+1$, the radial and vertical epicyclic frequencies are
\begin{align}
 (\Omega_r^{(t)})^2=\frac{\partial_r^2\mathcal V}{2g_{rr}(u^t)^2} \qquad \mathrm{and} \qquad
 (\Omega_\theta^{(t)})^2=\frac{\partial_\theta^2\mathcal V}{2g_{\theta\theta}(u^t)^2},
 \label{rotepi}
\end{align}
evaluated at $\theta=\pi/2$ and multiplied by $1-\alpha$ to obtain the asymptotically normalized rates. For $a=0$, these expressions reproduce Eqs.~\eqref{neutralphi} and \eqref{neutralr}, and for $\alpha=\beta=Q=0$ they reproduce the exact Kerr frequencies; we checked both limits numerically to machine precision. As an example, for $\alpha=0.05$, $\beta/M=0.10$, $Q/M=0.10$, and $\lambda_{\rm MM}=0.10$, increasing the spin from $a=0$ to $a=0.7M$ moves the horizon from $1.616M$ to $1.272M$, the ISCO from $4.926M$ to $2.299M$, and the inner $3:2$ radius from $8.673M$ to $4.608M$.

\begin{figure*}[t]
\centering
\includegraphics[width=\textwidth]{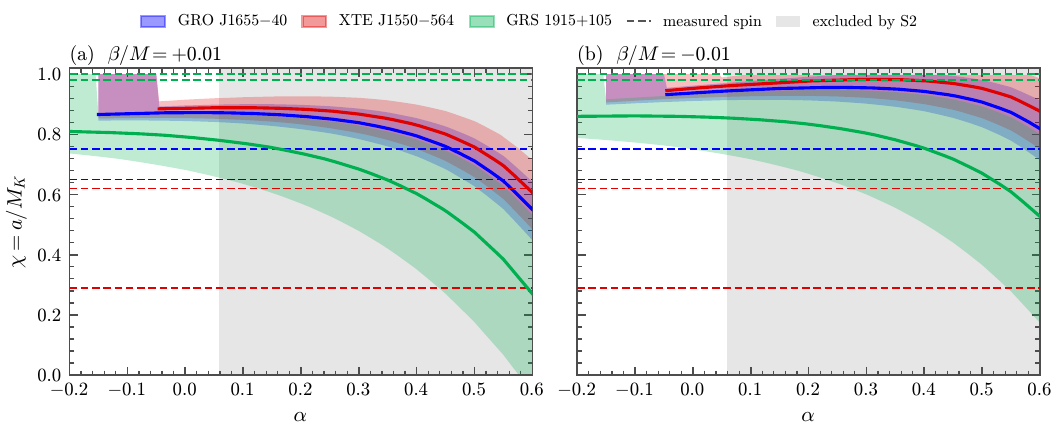}
\caption{Spin $\chi=a/M_K$ required by the vertical-radial $3:2$ resonance in the rotating exterior of Eq.~\eqref{rotmetric} as a function of $\alpha$, for $Qe^{-\lambda_{\rm MM}/2}/M=0.10$ and (a) $\beta/M=0.01$ or (b) $\beta/M=-0.01$. Solid lines use the central masses of Table~\ref{Tqpo}, and bands the $1\sigma$ mass and frequency errors. Dashed horizontal lines bound the measured spins~\cite{Shafee2006,Steiner2011,McClintock2006}. The gray region is excluded by the S2 orbit~\cite{Junior2024}. Missing curve segments require $\chi\geq0.998$ or have no horizon, and flat tops of the bands mark where the $1\sigma$ interval reaches $\chi=0.998$.}
\label{Frotation}
\end{figure*}

The Newman--Janis construction is not unique, and, for $\alpha\neq0$, its frame-dragging term $g_{t\phi}\to a\alpha\sin^2\theta/(1-\alpha)$ does not decay at large radius. To test how much the results depend on this choice, we compare it with a Lense--Thirring-type slow-rotation metric, obtained by adding $g_{t\phi}=-2Ma\sin^2\theta/r$ to Eq.~\eqref{metric}. The two metrics already differ at $O(a)$ unless $\alpha=\beta=Q=0$, where both reduce to linearized Kerr. We compare the linear responses $\partial X/\partial a$ at $a=0$ for $X=r_{\rm ISCO}$, $r_{3:2}$, and $M\widehat\Omega_\theta(r_{3:2})$. In the Kerr limit, both give $-3.266$, $-5.356$, and $0.0186$, which agree with the exact Kerr expansion. For $\beta/M=-0.10$ and $\alpha=0.10$, the two constructions agree within 7\% for all three quantities. For $\beta/M=0.10$, the Lense--Thirring-type responses are larger by about 20\%--50\%, so the Lense--Thirring-type metric requires less spin than the Newman--Janis metric to reproduce a given pair. In all cases, the sign of every response is the same: prograde rotation moves the ISCO and the $3:2$ radius inward and raises the frequency. The $\alpha$ dependence in Fig.~\ref{Frotation} is set mainly by the static rate at $a=0$, which is exact and rises with $\alpha$ (Fig.~\ref{Falpha}). The qualitative conclusions below therefore do not depend on the Newman--Janis choice, while the quoted spins and $\alpha$ intervals carry an uncertainty comparable to the difference between the two constructions. The Newman--Janis values are the conservative ones for $\beta>0$.

Rotation splits the vertical frequency from the azimuthal one. We adopt the vertical-radial parametric resonance $2\widehat\Omega_\theta=3\widehat\Omega_r$ of Refs.~\cite{AbramowiczKluzniak,Torok}, which reduces to Eq.~\eqref{resonancecondition} when $a=0$, and identify $\nu_U$ with $\widehat\Omega_\theta/2\pi$. For each source of Table~\ref{Tqpo}, we then solve $M_K\widehat\Omega_\theta=\bar\Omega_{\rm req}$ for the spin $\chi=a/M_K$ at fixed $\alpha$. We use $\beta/M=\pm0.01$, the largest values compatible with an untruncated halo (Sec.~\ref{s2}), and $Qe^{-\lambda_{\rm MM}/2}/M=0.10$, since astrophysical black holes are expected to carry little charge.

In Kerr, this procedure gives $\chi=0.91$ ($0.88$--$0.93$), $0.93$ ($0.89$--$0.95$), and $0.83$ ($0.72$--$0.91$) for GRO~J1655$-$40, XTE~J1550$-$564, and GRS~1915$+$105, where the ranges follow from the mass errors. The corresponding measurements are $0.65$--$0.75$ from continuum fitting~\cite{Shafee2006}, $0.49^{+0.13}_{-0.20}$ from the combined continuum and Fe-line analysis~\cite{Steiner2011}, and $\chi>0.98$~\cite{McClintock2006}. The first two sources thus require more spin than measured, and the third requires less.

Figure~\ref{Frotation} shows how this changes with $\alpha$. Once the mass is calibrated by $M_K$, the required spins depend only weakly on $\alpha$ inside the S2 bound. For $\beta/M=0.01$ [panel (a)], they are $0.87$, $0.89$, and $0.79$ at $\alpha=0$ and $0.87$, $0.89$, and $0.77$ at $\alpha=0.10$, and they fall appreciably only for $\alpha\gtrsim0.3$. The measured spin of GRO~J1655$-$40 is reached for $\alpha\gtrsim0.37$ and that of XTE~J1550$-$564 for $\alpha\gtrsim0.53$, both far outside the S2 bound. For the energy-condition-preserving choice $\beta/M=-0.01$ [panel (b)], the required spins are higher, $0.94$ and $0.95$ for the first two sources at $\alpha=0$, and only GRO~J1655$-$40 reaches its measured spin, for $\alpha\gtrsim0.57$. GRS~1915$+$105 requires less spin than measured for every $\alpha$, as it already does in Kerr. The sign of $\beta$ matters more than $\alpha$ inside the S2 bound: $\beta/M=\pm0.01$ moves the required spins by about $\mp0.04$ relative to Kerr.

These results have two caveats. The spin measurements assume the Kerr metric, and refitting the spectra in the metric of Eq.~\eqref{rotmetric} would shift them. The identification of the GRS~1915$+$105 pair is also less secure than that of the other two sources. With these caveats, rotation remains necessary, and a Kalb--Ramond background inside the S2 bound does not remove the tension between the resonance spins and the continuum-fitting spins.

\subsection{Joint Bayesian analysis}
\label{sec:mcmc}

The spin scans fix all parameters but one. To determine which combinations the three sources constrain jointly, we sample the posterior of $\boldsymbol\theta=(\alpha,\beta,q,\chi_1,\chi_2,\chi_3,M_{K,1},M_{K,2},M_{K,3})$, with $q=Qe^{-\lambda_{\rm MM}/2}/M$, given the three upper frequencies. The likelihood is Gaussian in $\nu_U$ with $\sigma_\nu=3$~Hz, and the masses carry Gaussian priors with the values of Table~\ref{Tqpo}. The priors on the global parameters are uniform in $-0.2\leq\alpha\leq0.6$, $|\beta|\leq0.04M$, and $0\leq q\leq0.5$, and the spins are uniform in $[0,0.998]$. The model rate $M_K\widehat\Omega_\theta(r_{3:2})$ is interpolated on a four-dimensional grid in $(\chi,\alpha,\beta,q)$ computed with the rotating exterior; its nodes reproduce the Kerr spins quoted above to two digits. We use the affine-invariant ensemble sampler \texttt{emcee}~\cite{emcee} with 64 walkers and $4\times10^4$ steps per run. The integrated autocorrelation times $\tau$ of the nine parameters are $400$--$1600$ steps. We discard $5\tau_{\max}$ steps as burn-in and thin by $\tau_{\min}/2$. The chain length is $24$--$99$ times $\tau_{\max}$, and every parameter has at least 1200 effective samples. These checks are needed: in shorter chains of $6000$ steps, the lower tail of the posterior of $\alpha$ had not converged. We consider three runs: (i) free spins; (ii) measured spins, with Gaussian priors $\chi_1=0.70\pm0.05$ and $\chi_2=0.49\pm0.165$ and the bound $\chi_3\geq0.98$; and (iii) measured spins together with the S2 bound $-0.185\leq\alpha\leq0.061$ as a prior. Only run (iii) includes an external bound on $\alpha$. No run includes the shadow, which does not constrain $\alpha$ once the mass is calibrated by $M_K$ (Sec.~\ref{s9}).

\begin{figure*}[t]
\centering
\includegraphics[width=\textwidth]{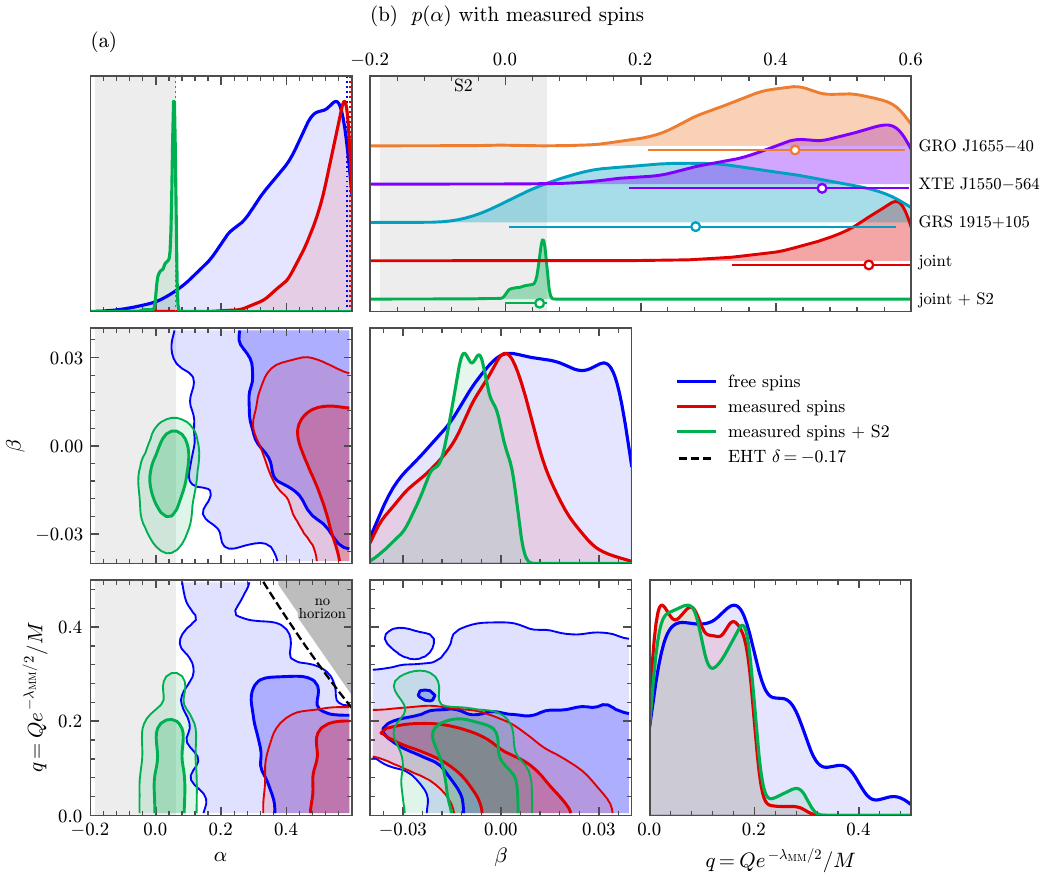}
\caption{Joint Bayesian analysis of the three $3:2$ QPO pairs in the rotating exterior, with the spins and masses marginalized. (a) Triangle plot of $\alpha$, $\beta$, and $q=Qe^{-\lambda_{\rm MM}/2}/M$: one-dimensional posteriors, normalized to their maxima, on the diagonal, and joint posteriors below it, for free spins (blue), measured spins (red), and measured spins with the S2 bound on $\alpha$ as a prior (green). Contours enclose 68\% and 95\% of the probability, and dotted vertical lines in the top-left panel mark the 95\% upper limits on $\alpha$. The gray band is the S2-allowed interval~\cite{Junior2024}. In the $(\alpha,q)$ panel, the dashed line marks $\delta=-0.17$, the $1\sigma$ lower bound on the shadow deviation of Sgr~A* (VLTI) and M87*~\cite{EHTSgrAVI,Psaltis2020}, and the dark region has no horizon. (b) Ridgeline of the posteriors of $\alpha$ with measured spins, for each source separately, for the joint fit, and for the joint fit with the S2 prior. Circles mark the medians, and horizontal bars the central 95\% intervals.}
\label{Fmcmc}
\end{figure*}

Figure~\ref{Fmcmc} summarizes the nine-dimensional posterior. Panel (a) is a triangle plot of the three global parameters $(\alpha,\beta,q)$, marginalized over the spins and masses. The diagonal panels show the one-dimensional posteriors, normalized to their maxima, and the off-diagonal panels show the joint two-dimensional posteriors, with contours enclosing 68\% and 95\% of the probability. The three colors are the three runs. Panel (b) shows only $\alpha$, in a ridgeline layout. Each row is the posterior of $\alpha$ from one fit with measured spins, for a single source or for the three combined, and the bar below each curve is the central 95\% interval. The gray band in both panels is the interval allowed by S2. The small islands in the two-dimensional panels reflect the finite sampling and the interpolation of the rate between the nodes of the grid in $\beta$, and they carry no physical meaning.

The three runs must be read differently. With free spins (blue), the fit is equally good for every $\alpha$: the maximum log posterior varies only between $-0.55$ and $-0.06$ across the prior range. For each $\alpha$ there is a spin triple that reproduces the three frequencies, and the median spins decrease from $(0.81,0.83,0.72)$ for $\alpha<0.061$ to $(0.69,0.73,0.45)$ for $\alpha>0.4$, because, at fixed spin, the rate rises with $\alpha$ (Fig.~\ref{Falpha}). The rise of the blue posterior toward large $\alpha$ is therefore a volume effect of the priors, not a preference of the data, and its 95\% upper limit, $\alpha<0.586$, is set by the prior edge. The QPOs alone do not bound $\alpha$.

With measured spins (red), the preference for large $\alpha$ comes from the likelihood. The best fit improves monotonically with $\alpha$, from a maximum log posterior of $-11.6$ for $0.061<\alpha<0.2$ to $-3.9$ for $\alpha>0.4$, and no sample with $\alpha<0.061$ survives. The mechanism is that of Fig.~\ref{Frotation}: GRO~J1655$-$40 and XTE~J1550$-$564 require more spin in Kerr than measured, and a larger $\alpha$ raises the rate at the measured spin. Accordingly, $\alpha$ and $\chi_1$ are anticorrelated, with a correlation coefficient of $-0.21$. The posterior of $\alpha$ has a median of $0.54$ and gives $\alpha>0.34$ at 97.5\% probability. Panel (b) separates the sources. GRO~J1655$-$40 and XTE~J1550$-$564 each prefer large $\alpha$, with 2.5th percentiles of $0.21$ and $0.18$, respectively. GRS~1915$+$105 behaves differently, because its measured spin, $\chi\geq0.98$, gives too high a rate in Kerr. It is accommodated mainly by $\beta<0$, with a median of $\beta=-0.027M$, and by a larger mass, so its posterior of $\alpha$ is broad, with a 2.5th percentile of $0.01$. In the joint fit, its mass rises to $16.9M_\odot$, $2.3\sigma$ above its prior.

In the off-diagonal panels, $\alpha$, $\beta>0$, and $q$ all raise the rate at fixed spin, so they trade off against each other. This produces anticorrelations, most clearly between $\beta$ and $q$, with a coefficient of $-0.69$ in the run with measured spins, and between $\alpha$ and $q$ in the run with free spins, with a coefficient of $-0.49$. The charge and the halo remain weakly constrained, with $|\beta|\lesssim0.036M$ at 95\% probability in all runs and $q<0.21$ in runs (ii) and (iii). The dashed line in the $(\alpha,q)$ panel marks the $1\sigma$ shadow bound $\delta=-0.17$. The posteriors lie almost entirely below it, so the shadow barely cuts into the region favored by the QPOs. When the S2 bound is added (green), the posterior of $\alpha$ piles up against its upper edge, $\alpha=0.051^{+0.007}_{-0.032}$. The data then compensate through the spins, whose medians for GRO~J1655$-$40 and XTE~J1550$-$564 rise to $0.85$ and $0.93$ ($3.0\sigma$ and $2.6\sigma$ above their priors), and the maximum log posterior drops by about 8.5.

We tested the sensitivity of run (ii) to two choices. The frequency error $\sigma_\nu=3$~Hz is a representative width of the twin peaks rather than a measured uncertainty. Halving it to $1.5$~Hz or doubling it to $6$~Hz leaves the median of $\alpha$ at $0.53$--$0.54$ and places the 2.5th percentile between $0.18$ and $0.32$. The spin priors come from Kerr-based fits of the X-ray continuum and the iron line, and they would shift if the spectra were refitted in the present metric. Doubling the widths of the Gaussian spin priors and relaxing the bound on GRS~1915$+$105 to $\chi_3\geq0.90$, as a crude allowance for this systematic effect, lowers the 2.5th percentile of $\alpha$ to $0.09$, keeps the median at $0.46$, and raises the maximum log posterior to $-2.4$. The preference for large $\alpha$ therefore weakens, but does not disappear, when the spin systematics are inflated.

The joint analysis therefore sharpens the conclusion of the spin scans, and its preference for large $\alpha$ should be read as a tension, not as a detection. The $3:2$ pairs and the continuum-fitting spins can be reconciled in this exterior only with $\alpha\gtrsim0.1$--$0.3$, which the S2 orbit excludes. Taken at face value, the S2 bound remains the strongest limit on $\alpha$, $\alpha\leq0.061$, and the QPOs add no independent upper limit. The tension that remains within this bound is the one already present in Kerr, which points to the resonance model or the spin systematics rather than to the Kalb--Ramond background.

\section{Shadows and ray-traced images}
\label{s9}

\subsection{Shadow size and the mass calibration}

For the static exterior, the photon sphere $r_p$ is the largest root of $rA'=2A$ outside the horizon, and the critical impact parameter is $b_c=r_p/\sqrt{A(r_p)}$. A distant static observer measures the angle $\sin\vartheta=\sqrt{A_\infty}\,b/r$, with $A_\infty=1/(1-\alpha)$, so the shadow has the angular radius $\theta_{\rm sh}=b_c/[\sqrt{1-\alpha}\,D]$ at distance $D$. The Event Horizon Telescope reports the fractional deviation $\delta=\theta_{\rm sh}/(3\sqrt3\,\theta_g)-1$, where $\theta_g=M_K/D$ uses the mass measured from stellar orbits~\cite{EHTSgrAVI,Psaltis2020}. In our notation,
\begin{align}
 \delta=\frac{b_c}{3\sqrt3\,(1-\alpha)^{3/2}M}-1 .
 \label{deltadef}
\end{align}
For the pure Kalb--Ramond exterior, $r_p=3M_K$ and $b_c=3\sqrt3\,(1-\alpha)^{3/2}M$, so $\delta=0$ for every $\alpha$. The shadow is then indistinguishable from that of a Schwarzschild black hole of the same dynamical mass. Bounds on $\alpha$ from the shadow size, such as the one quoted in Sec.~\ref{sec:qpo}, require the metric mass $M$ instead of $M_K$. Once the mass is calibrated dynamically, the shadow constrains only the charge and halo terms, through the combination $Q^2\ee^{-\lambda_{\rm MM}}/(1-\alpha)^3$ in units of $M_K^2$ and through $\beta$. For $\beta/M=\pm0.01$, $\delta$ changes by $\mp0.028$, and a charge alone always gives $\delta<0$, as in Reissner--Nordstr\"om.

\begin{figure*}[t]
\centering
\includegraphics[width=\textwidth]{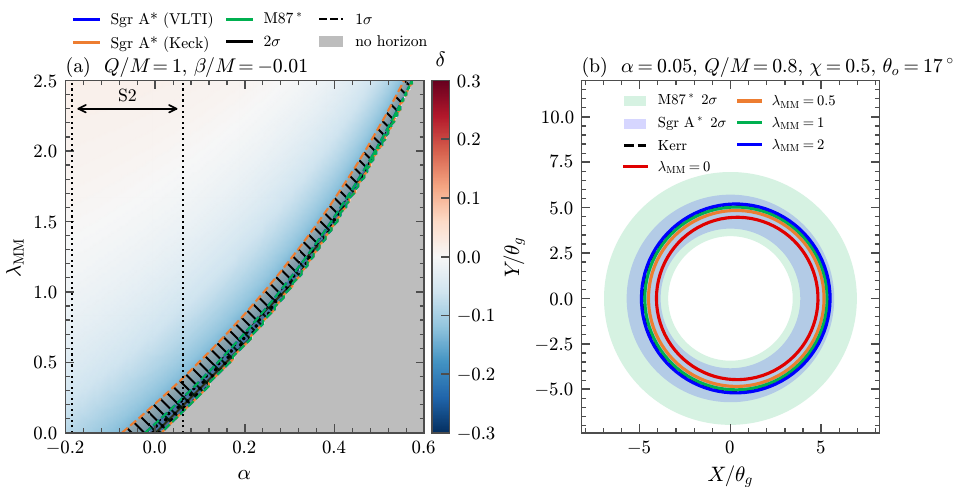}
\caption{Shadow-size constraints in the $M_K$ calibration. (a) Fractional shadow deviation $\delta$ of the static exterior in the $(\alpha,\lambda_{\rm MM})$ plane for $Q/M=1$ and $\beta/M=-0.01$. Colored lines are the $1\sigma$ (dashed) and $2\sigma$ (solid) lower bounds from Sgr~A* with the VLTI (blue) and Keck (orange) priors~\cite{EHTSgrAVI} and from M87* (green)~\cite{Psaltis2020}, and hatched regions are excluded at $1\sigma$. Dotted lines bound the S2-allowed interval of $\alpha$~\cite{Junior2024}, and the gray region has no horizon. (b) Shadow contours of the rotating exterior for $\alpha=0.05$, $Q/M=0.8$, $\beta/M=-0.01$, $\chi=0.5$, and $\theta_o=17^\circ$, for several $\lambda_{\rm MM}$, compared with Kerr (dashed) and with the $2\sigma$ ring-size bands of M87* (green) and Sgr~A* (blue).}
\label{Feht}
\end{figure*}

Figure~\ref{Feht}(a) maps $\delta$ over the $(\alpha,\lambda_{\rm MM})$ plane for $Q/M=1$ and $\beta/M=-0.01$. We use $\delta=-0.08\pm0.09$ and $-0.04^{+0.09}_{-0.10}$ for Sgr~A* with the VLTI and Keck mass-to-distance ratios~\cite{EHTSgrAVI}, and $\delta=0\pm0.17$ for M87*~\cite{Psaltis2020}. Larger $\lambda_{\rm MM}$ screens the charge and moves the geometry away from extremality, while larger $\alpha$ moves it toward extremality, because the charge per unit $M_K^2$ grows as $(1-\alpha)^{-3}$. The hatched regions, excluded at $1\sigma$, form a narrow band along the extremal boundary. In this slice, $\delta\geq-0.20$ everywhere, so no part of the plane with a horizon is excluded at $2\sigma$. The shadow size thus quantifies how much ModMax screening a given $\alpha$ requires to avoid near-extremality, but it does not bound $\alpha$ by itself. Figure~\ref{Feht}(b) shows the corresponding shadow contours of the rotating exterior for $\chi=0.5$ at the M87* inclination $\theta_o=17^\circ$~\cite{EHTM87}, compared with the $2\sigma$ bands of both sources. The contours shrink as $\lambda_{\rm MM}$ decreases and the effective charge grows.

\subsection{Thin-disk images}

The shadow is the boundary of a region in the image, but what the Event Horizon Telescope observes is the emission around it. Thin-disk images of the uncharged Kalb--Ramond exterior with the same logarithmic matter term have been computed in Ref.~\cite{Liang2026}, in the metric normalization. We extend them to the charged ModMax case, to a Keplerian emitting flow, and to the $M_K$ calibration. We compute images of a geometrically thin, optically thin disk in the equatorial plane by backward ray tracing, following the classification of Gralla, Holz, and Wald~\cite{GrallaHolzWald2019}. A photon with impact parameter $b$ obeys
\begin{align}
 \left(\frac{\dd u}{\dd\psi}\right)^2=\frac{1}{b^2}-u^2A(1/u),\qquad u=\frac1r ,
 \label{photonorbit}
\end{align}
in its orbital plane, where $\psi$ is the angle swept from the direction of the observer. For an observer at inclination $\theta_o$ and a pixel at polar angle $\varphi$ on the screen, the orbital plane crosses the equatorial plane at $\psi_n=\psi_0+n\pi$, with $\cot\psi_0=-\sin\varphi\tan\theta_o$. The crossings $n=0,1,2$ define the direct image, the lensing ring, and the photon ring~\cite{GrallaHolzWald2019}. Each crossing outside the horizon adds the intensity $g^4I_{\rm em}(r_n)$, where $g$ is the ratio of observed to emitted photon energy. The gas moves on prograde Keplerian circular orbits outside the ISCO and plunges inside it along the geodesic with the energy and angular momentum of the ISCO orbit~\cite{GrallaLupsascaMarrone2020}. For a photon with energy $E$ and angular-momentum component $L_z=\lambda E$ along the disk axis, where $\lambda=-X\sin\theta_o$, with the horizontal screen coordinate $X$ expressed in units of the impact parameter, the redshift factor is
\begin{align}
 g=\frac{\sqrt{1-\alpha}}{u^t-\lambda u^\phi-p_ru^r/E},
 \label{redshiftg}
\end{align}
where $u^\mu$ is the four-velocity of the gas and $p_r$ is the radial momentum of the photon. For circular orbits, $u^r=0$ and $u^\phi=\Omega_\phi^{(t)}u^t$, so Eq.~\eqref{redshiftg} combines the gravitational and transverse Doppler shifts with the Doppler boost $1/(1-\lambda\Omega_\phi^{(t)})$. The factor $\sqrt{1-\alpha}$ converts the coordinate energy to the energy measured with the normalized time $T$. The emitted profile $I_{\rm em}$ is the Johnson-SU profile of Ref.~\cite{GrallaLupsascaMarrone2020} with its inner edge at the horizon, $\gamma=-3/2$, and width $\sigma=M_K/2$. We integrate Eq.~\eqref{photonorbit} with a fourth-order Runge--Kutta scheme for 3000 impact parameters clustered around $b_c$ and interpolate the crossing radii on the screen. In the Schwarzschild limit, the code reproduces the face-on lensing-ring and photon-ring intervals $5.02M<b<6.16M$ and $5.19M<b<5.23M$ of Ref.~\cite{GrallaHolzWald2019}.

\begin{figure*}[t]
\centering
\includegraphics[width=\textwidth]{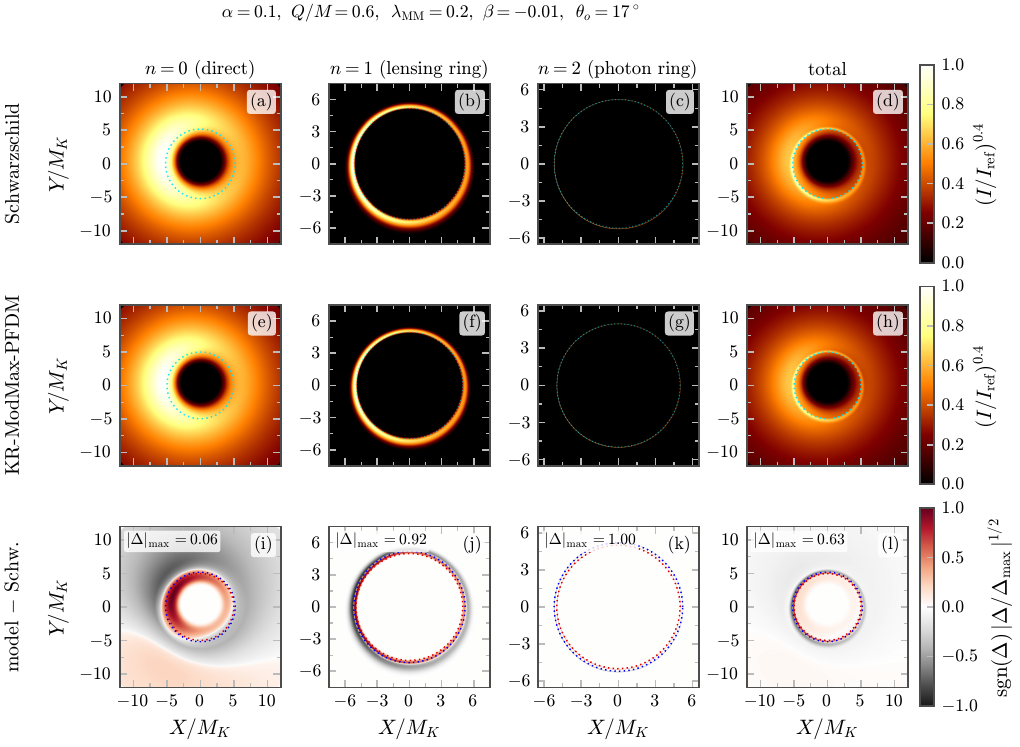}
\caption{Ray-traced images of a thin, optically thin disk at $\theta_o=17^\circ$, with lengths in units of $M_K$. Columns show the direct image ($n=0$), the lensing ring ($n=1$), the photon ring ($n=2$), and their sum. Top row: Schwarzschild (a)--(d). Middle row: the Kalb--Ramond--ModMax exterior with $\alpha=0.10$, $Q/M=0.60$, $\lambda_{\rm MM}=0.20$, and $\beta/M=-0.01$ (e)--(h). The gas follows Keplerian orbits outside the ISCO and plunges inside it, and its approaching side lies on the left. Intensities are normalized to the Schwarzschild maximum of each column and displayed as $(I/I_{\rm ref})^{0.4}$. Bottom row: the difference $\Delta=(I-I_{\rm Schw})/I_{\rm ref}$, displayed as ${\rm sgn}(\Delta)|\Delta/\Delta_{\max}|^{1/2}$, with $|\Delta|_{\max}$ quoted in each panel (i)--(l). Dotted circles are the critical curves of Schwarzschild (cyan in the top row, blue in the bottom row) and of the exterior (cyan in the middle row, red in the bottom row).}
\label{Fimages17}
\end{figure*}

\begin{figure*}[t]
\centering
\includegraphics[width=\textwidth]{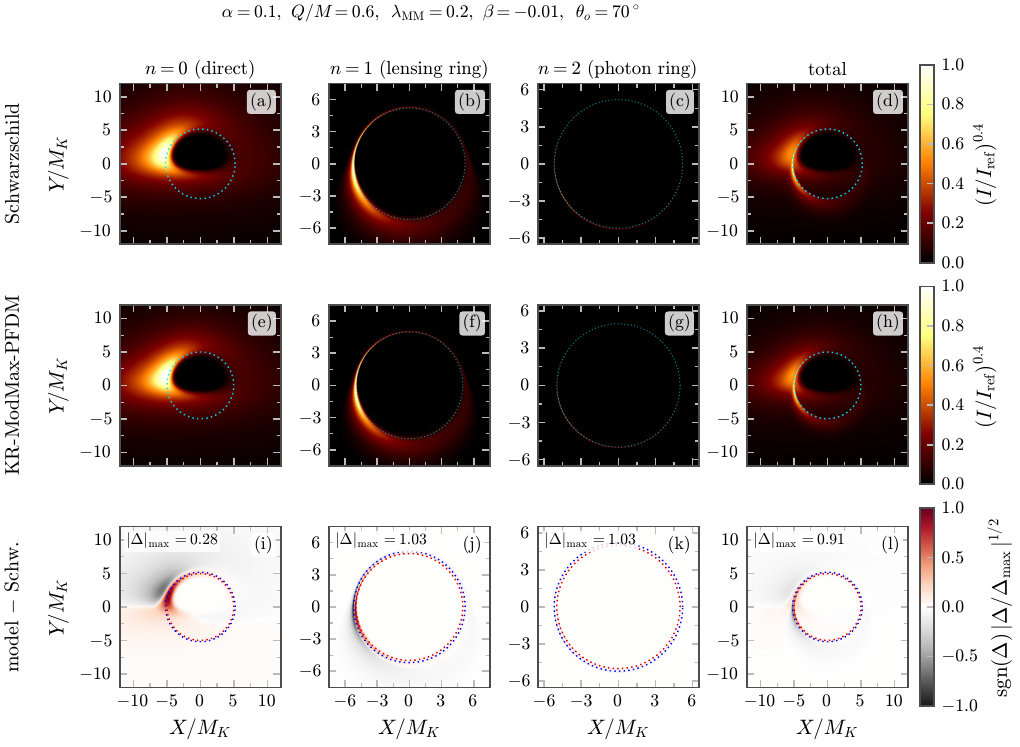}
\caption{Same as Fig.~\ref{Fimages17} at $\theta_o=70^\circ$.}
\label{Fimages70}
\end{figure*}

The images use the static metric, with the gas rotating so that its approaching side lies at $X<0$. At $\theta_o=17^\circ$, the shadow contours of the rotating exterior in Fig.~\ref{Feht}(b) are displaced by about $0.3\theta_g$ and differ from circles by less than 0.3\% for $\chi=0.5$, so the static images capture the effect of the parameters at the M87* inclination. Figure~\ref{Fimages17} compares Schwarzschild [top row] with the exterior for $\alpha=0.10$, $Q/M=0.60$, $\lambda_{\rm MM}=0.20$, and $\beta/M=-0.01$ [middle row], at the same $M_K$. Its critical curve has a radius of $4.99M_K$ instead of $3\sqrt3\,M_K=5.20M_K$, so $\delta=-0.040$, inside the $1\sigma$ intervals of both sources. The horizon moves from $2M_K$ to $1.84M_K$, and the ISCO from $6M_K$ to $5.53M_K$. The direct image [(a) and (e)] then extends slightly farther inward, the lensing ring [(b) and (f)] becomes narrower and shrinks with the critical curve, and the photon ring [(c) and (g)] follows the critical curve. At this inclination, the Doppler boost produces only a mild left-right asymmetry. The bottom row shows the difference. In the direct image [(i)], the change is small, $|\Delta|\leq0.06$: the emission brightens just outside the shadow, where the plunging region and the horizon have moved inward, and dims slightly farther out. The rings show a dipolar pattern, with an excess inside and a deficit outside the Schwarzschild ring [(j) and (k)], and this pattern dominates the total image [(l)]. Figure~\ref{Fimages70} repeats the calculation at $\theta_o=70^\circ$, close to the orbital inclinations of the microquasars of Sec.~\ref{sec:qpo}. There, the Doppler boost dominates the image. The approaching side of the direct image forms a bright crescent, the receding side is strongly dimmed, the direct image of the far side is lifted above the shadow, and the lensing ring is concentrated on the near, approaching side. The pattern of differences is the same as at $17^\circ$, but it is concentrated where the emission is boosted.

\subsection{Photon-ring self-similarity and the Kalb--Ramond parameter}

\begin{figure*}[t]
\centering
\includegraphics[width=\textwidth]{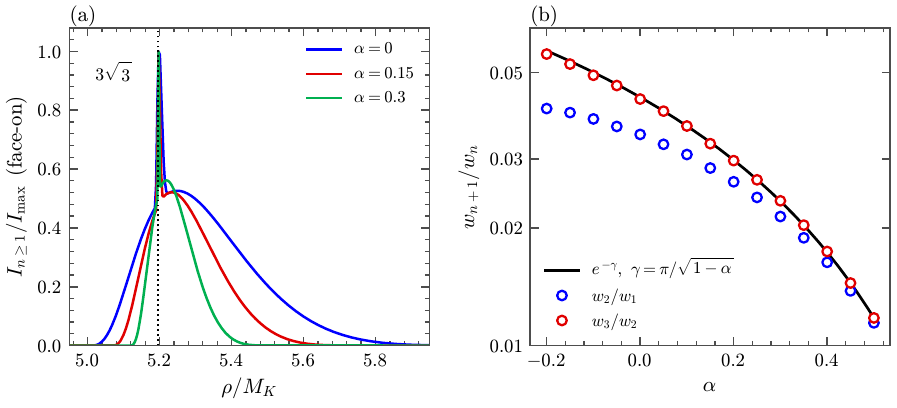}
\caption{Photon-ring self-similarity in the pure Kalb--Ramond exterior. (a) Face-on intensity of the lensing and photon rings ($n\geq1$) along a screen radius, for static emitters and $\alpha=0$, $0.15$, and $0.30$, normalized to the maximum of each curve. All curves share the critical radius $3\sqrt3\,M_K$ (dotted), but the rings narrow as $\alpha$ grows. (b) Ratio of successive subring widths from ray tracing, $w_2/w_1$ and $w_3/w_2$, compared with $\ee^{-\gamma}$ for the Lyapunov exponent $\gamma=\pi/\sqrt{1-\alpha}$ of Eq.~\eqref{lyapunov}.}
\label{Fring}
\end{figure*}

The pure Kalb--Ramond exterior gives the clearest example of an image-level signature that the shadow size misses. With $A=(1-2M_K/r)/(1-\alpha)$, Eq.~\eqref{photonorbit} becomes
\begin{align}
 \left(\frac{\dd u}{\dd\psi'}\right)^2=\frac{1}{b'^2}-u^2\left(1-2M_Ku\right),
 \label{KRmap}
\end{align}
with $\psi'=\psi/\sqrt{1-\alpha}$ and $b'=b/\sqrt{1-\alpha}$. This is the Schwarzschild equation for a mass $M_K$ in the variables $(\psi',b')$. Since $b'$ is also the screen radius, the critical curve is the Schwarzschild one, but a photon must sweep the Schwarzschild angle $\psi_n/\sqrt{1-\alpha}$ to reach its $n$th crossing. The solid-angle excess of Eq.~\eqref{normalization} thus acts as extra bending. Near the critical curve, the Schwarzschild sweep grows as $\psi'\simeq-\ln|b'-b_c|$. One more half orbit in $\psi$ requires an additional $\pi/\sqrt{1-\alpha}$ in $\psi'$, so the widths $w_n$ of successive subrings obey
\begin{align}
 \frac{w_{n+1}}{w_n}\to\ee^{-\gamma},\qquad \gamma=\frac{\pi}{\sqrt{1-\alpha}} ,
 \label{lyapunov}
\end{align}
where $\gamma$ is the Lyapunov exponent of the photon sphere per half orbit. Figure~\ref{Fring}(b) confirms Eq.~\eqref{lyapunov}: the ratio $w_3/w_2$ computed by ray tracing agrees with $\ee^{-\gamma}$ to within 0.5\% for $-0.2\leq\alpha\leq0.5$. The lensing ring narrows as well. Its face-on width decreases from $1.15M_K$ at $\alpha=0$ to $0.84M_K$ at $\alpha=0.10$ and $0.59M_K$ at $\alpha=0.20$ [Fig.~\ref{Fring}(a)]. The ratio $w_{n+1}/w_n$ is the quantity that interferometric measurements of the photon ring target~\cite{Johnson2020}, and it has been proposed as a discriminant of non-Kerr geometries because it varies more strongly than the ring shape~\cite{Staelens2023}. Equation~\eqref{lyapunov} shows that, for the Kalb--Ramond exterior, it measures $\alpha$ independently of the mass calibration. The Lyapunov exponent of the Kalb--Ramond exterior with a logarithmic matter term has been evaluated numerically, in time units, through the eikonal limit of its quasinormal modes~\cite{Liang2026}. The closed form of Eq.~\eqref{lyapunov}, its origin in the solid-angle excess, and its role in breaking the shadow-size degeneracy are, to our knowledge, new. The same mechanism applies to any exterior whose metric function differs from the Schwarzschild one by a constant factor, such as the global-monopole geometry. For $\alpha=0.061$, at the S2 bound, $\gamma$ differs from its Schwarzschild value by 3.2\%.

\section{Discussion and conclusions}
\label{s7}

The azimuthal, radial, and periastron frequencies expose different aspects of the charged Kalb--Ramond--ModMax exterior. The neutral circular sequence depends on the metric charge coefficient $Q^2\ee^{-\lambda_{\rm MM}}/(1-\alpha)^2$, so neutral orbital data alone are degenerate in $Q$ and $\lambda_{\rm MM}$ at fixed $\alpha$ and $\beta$. The electric force adds a second dependence proportional to $eQ\ee^{-\lambda_{\rm MM}}/(1-\alpha)$. If the particle charge is known independently, this offers, in principle, a way to separate the metric and electric contributions. An unknown charge-to-mass ratio, the orbital radius, and the environmental parameters remain sources of degeneracy in a fit. The common conical time rescaling cancels in ratios, while the solid angle and the metric derivatives retain a physical dependence on $\alpha$.

The pole-dipole calculation separates the orbital coupling of spin from the electromagnetic correction to the momentum-velocity relation. The explicit correction in that relation survives in the azimuthal rate, while its radial and temporal factors cancel in the coordinate-time radial epicycle. The neutral Schwarzschild limit reproduces the known inward ISCO shift for parallel spin. In the reference exterior, a parallel spin of $0.05M$ for a neutral body shifts the ISCO from $4.13709M$ to $4.04762M$ and the inner $3:2$ radius from $7.10741M$ to $6.96233M$. At fixed radius, the periastron rate gives a stronger fractional response than the azimuthal rate because the spin shifts the two frequencies entering the difference in opposite directions. The polar dynamics contain a symmetry-protected common tilt with zero nodal rate and a distinct precession associated with the relative spin tilt.

The Kalb--Ramond parameter acts on observables in a way that depends on how the mass is calibrated. In units of the Keplerian mass $M_K=(1-\alpha)M$, the pure Kalb--Ramond exterior has the Schwarzschild ISCO and shadow radius, and $\alpha$ enters only through the solid-angle excess, which multiplies the squared epicyclic ratio by $1/(1-\alpha)$ and the photon-ring Lyapunov exponent by $1/\sqrt{1-\alpha}$. The charge and matter terms carry the remaining dependence, since their coefficients grow with $\alpha$ in units of $M_K$. In the static exterior, the $3:2$ pairs of GRO~J1655$-$40, XTE~J1550$-$564, and GRS~1915$+$105 then require $\alpha\gtrsim0.25$, a near-extremal geometry, and the exotic branch $\beta>0$. In the rotating extension, a Kalb--Ramond background inside the S2 bound changes the resonance spins only slightly. The joint Bayesian analysis gives no upper limit on $\alpha$ from the QPOs, and, with the measured spins, it prefers $\alpha>0.34$ at 97.5\% probability. This is a tension with the S2 bound, not evidence for a Kalb--Ramond background. The preference weakens to $\alpha>0.09$ when the spin priors, which come from Kerr-based spectral fits, are broadened, so it reflects mainly the known mismatch between the resonance spins and the continuum-fitting spins. Within the S2 bound, the tension between the resonance spins and the continuum-fitting spins is the one already present in Kerr. A refit of the spin measurements in the modified metric, an exact rotating solution of the field equations, and an emitting-flow model of the twin peaks are the natural next steps. The positive logarithmic matter term can bound the stable orbits from both sides, at the price of violating the null energy condition. The negative term satisfies all standard energy conditions and supports no outer edge. This makes the choice of the inner $3:2$ root physically significant. An outer commensurability can exist, but its location can be exponentially sensitive to $\beta$ and to the radial extent of the fitted matter profile. For an untruncated halo, the mass calibration at the binary orbit also limits the logarithmic coefficient to $|\beta|\lesssim0.01M$.

The shadow size of Sgr~A* and M87* does not bound $\alpha$ once the mass is calibrated dynamically. It constrains the effective charge per unit $M_K^2$, which grows as $(1-\alpha)^{-3}$, and excludes only a narrow near-extremal band at $1\sigma$. The ray-traced images show where the information on $\alpha$ resides instead. The lensing and photon rings narrow as $\alpha$ grows, and the ratio of successive subring widths follows $\ee^{-\pi/\sqrt{1-\alpha}}$ independently of the mass. Measurements of the photon-ring structure by space-based interferometry~\cite{Johnson2020} could therefore test the Kalb--Ramond background at the level of the S2 bound, where $\gamma$ differs from its Schwarzschild value by 3\%.

An application to QPO data requires, besides the mass calibration used here, a model that maps the calculated rates to peaks in the radiation. For accreting matter, the effective electric charge can be altered by collective plasma effects. Spin-curvature shifts are limited by the specific spin of the chosen test body. For instance, a compact secondary with a dimensionless intrinsic spin $\chi=s/m^2$ has $|\sigma_M|/M=\chi\,m/M$, which tends to zero in the extreme-mass-ratio limit at fixed $\chi$. The reference parameters quantify the response of the test-body model. The rotating metric of Sec.~\ref{s8} also allows genuine nodal precession of an inclined orbit, and an emitting-flow calculation could assess which of the kinematic commensurabilities are excited and observable.

\begin{acknowledgments}

This work was supported in part by the S\~ao Paulo Research Foundation (FAPESP) through Grant No.~2025/05176-7 (F. C. E. Lima) and by the National Council for Scientific and Technological Development (CNPq) through Grant No.~151845/2025-5 (F. M. Belchior). E.O.S. acknowledges support from the Conselho Nacional de Desenvolvimento Cient\'ifico e Tecnol\'ogico (CNPq), under Grant No.~305427/2026-1, and from the Funda\c{c}\~ao de Amparo \`a Pesquisa e ao Desenvolvimento Cient\'ifico e Tecnol\'ogico do Maranh\~ao (FAPEMA),
under Grant No.~UNIVERSAL-06395/22.
\end{acknowledgments}

\section*{Data availability}
The numerical data supporting this study are available from the corresponding author upon reasonable request.

\section*{Declaration of competing interest}
The authors declare that they have no known competing financial interests or personal relationships that could have appeared to influence the work reported in this paper.

\appendix
\section{Derivative and limiting-case checks}
\label{checks}

For evaluation at fixed $(\cE,\cJ)$, let $B$ be defined as in Eq.~\eqref{radialspin}, with $\cU'=-e\Phi'$ and $\cU''=-e\Phi''$. Then
\begin{align}
 \cR_s'={}&2\cU\cU'-A'(1+\cJ^2/r^2)
    +2A\cJ^2/r^3 \nonumber\\
    &+\sigma_M\cJ(\cU'B+\cU B'),
 \label{Rfirst}
\end{align}
and
\begin{align}
 \cR_s''={}&2(\cU')^2+2\cU\cU''-A''(1+\cJ^2/r^2)
          \nonumber\\
    &+4A'\cJ^2/r^3-6A\cJ^2/r^4 \nonumber\\
    &+\sigma_M\cJ(\cU''B+2\cU'B'+\cU B'').
 \label{Rsecond}
\end{align}
With $C=q_{\rm eff}^2/(1-\alpha)^2$ and $L=\ln(r/|\beta|)$, the required background derivatives are
\begin{align}
 A'=\frac{2M+\tfrac{\beta}{1-\alpha}(1-L)}{r^2}-\frac{2C}{r^3},
 \label{Afirst}
\end{align}
\begin{align}
 A''=\frac{-4M+\tfrac{\beta}{1-\alpha}(2L-3)}{r^3}+\frac{6C}{r^4},
 \label{Asecond}
\end{align}
and
\begin{align}
 A'''=\frac{12M+\tfrac{\beta}{1-\alpha}(11-6L)}{r^4}-\frac{24C}{r^5}.
 \label{Athird}
\end{align}
All logarithmic terms proportional to $\beta$ vanish at $\beta=0$ by continuity. The Coulomb potential satisfies $\Phi'=-\Phi/r$ and $\Phi''=2\Phi/r^2$. An independent check of the circular force balance follows from the radial component of Eq.~\eqref{MPDforce}:
\begin{align}
 \frac{AA'}{2}u^t P^t-Ar u^\phi P^\phi
   ={}&-e A\Phi' u^t \nonumber\\
      &+\frac{\sigma_M U K}{2r^2}(A'-r A'')
           +O(\sigma_M^2).
 \label{radialforcecheck}
\end{align}
The circular solutions satisfy this equation and the mass shell to the retained order.

For a neutral particle in Schwarzschild spacetime, Eqs.~\eqref{neutralphi} and \eqref{neutralr} give $(\Omega_\phi^{(t)})^2=M/r^3$ and $(\Omega_r^{(t)})^2=(M/r^3)(1-6M/r)$. The spinless ISCO and the $3:2$ radius are therefore $6M$ and $54M/5$, respectively. With $\sigma_M>0$ parallel to the orbital angular momentum, Eq.~\eqref{radialspin} gives
\begin{align}
 r_{\rm ISCO}=6M-2\sqrt{\tfrac23}\,\sigma_M+O(\sigma_M^2/M),
 \label{schwspincheck}
\end{align}
in agreement with Ref.~\cite{Jefremov}. In the extremal Reissner--Nordstr\"om limit, with $Q=M$, a spinless body with $e=1$ admits $\cE=1$ and $\cJ=0$ at any $r>M$. Here, $\cU=1-M/r$, so the radial potential and both orbital frequencies vanish, as expected for exact static force balance. Equation~\eqref{radialspin} also respects simultaneous reversal of the spin and the azimuthal orientation, $(\sigma_M,\cJ)\mapsto(-\sigma_M,-\cJ)$.

\bibliography{references}
\end{document}